# A locking-robust quantum finite element formulation for nearly incompressible elasticity

**K. Solanki**[a,*]

[a] *School for Engineering of Matter, Transport and Energy*
*Arizona State University, PO Box 876106, Tempe, AZ 85287-6106, USA*

[*] *Corresponding author* Kiran Solanki (knsolank@asu.edu)

## Abstract

This manuscript examines how the volume constraint in nearly incompressible elasticity influences the quantum solution of the finite element equations. Interpolating pressure independently of displacement alleviates volumetric locking and leads to an indefinite system of equations. A first-order formulation is developed in which the displacement derivatives enter through maps from the nodes to the integration points. Displacement is represented on a sequence of nested grids, and the lumped mass matrix provides a local scaling for pressure. For a square clamped along one edge, the nonzero eigenvalue magnitudes remain bounded above and away from zero with increasing bulk modulus and mesh refinement, provided the mixed approximation satisfies the inf-sup condition. For a prescribed traction, the normalization required to compute the work on a quantum computer depends on whether the integration point variables are retained. Direct products of the finite element maps give a normalization proportional to the number of auxiliary grids. Retaining the integration point variables reduces this dependence to the square root of the number of grids. Although the smallest nonzero eigenvalue magnitude decreases in the first-order formulation, the reduction in normalization more than compensates for this change on all the meshes examined. Both representations give the same discrete compliance.

## 1. Introduction

A nearly incompressible solid can undergo considerable distortion with little change in volume. In a displacement finite element formulation, the same interpolation describes both modes of deformation. As the bulk modulus increases, a small error in the dilatation can introduce a large contribution to the strain energy. The finite element model can consequently underestimate the displacement under a prescribed load. The extent of this artificial stiffening, commonly referred to as volumetric locking, depends on the displacement interpolation and the constraints imposed on it by the volumetric part of the energy.

In a mixed formulation, pressure is interpolated independently of displacement, and the volume constraint is satisfied in a weak sense [1]. For instance, in a quadrilateral element with biquadratic displacement and bilinear pressure, the constraint acts on the part of the dilatation represented by the pressure space. The remaining displacement modes are free of this constraint, a distinction that becomes important as Poisson’s ratio approaches one-half. Introducing pressure also changes the character of the algebraic equations. The stiffness matrix of a constrained elastic solid is positive definite in a displacement formulation, whereas the mixed equations form a saddle point system. The stability of the mixed approximation provides a basis for preconditioning the displacement and pressure equations separately [2].

The choice of the finite element approximation has an additional consequence when the equations are solved on a quantum computer. A quantum linear system algorithm prepares a state proportional to the solution. In a mechanical problem the quantity of interest may be the work of an applied load, the strain energy, or a displacement averaged over part of the boundary. The cost of computing any of these quantities depends on how the stiffness matrix and the load are represented and how the magnitude of the response is recovered [3,4]. For example, two circuits representing the same stiffness matrix may require different normalizations. Although the matrix condition number is the same in both cases, the smaller normalized eigenvalues in one circuit require the inverse to be approximated closer to zero.

Several approaches to quantum finite element analysis make use of the local character of the interpolation. Arora et al. [5] used element contributions to construct the unitary operators for a variational solution of the steady heat equation. Their calculations illustrate the influence of element size, interpolation order, and material properties on the solution procedure. Kouskiya and Oskay [6] subsequently considered the nonlinear equilibrium equations of hyperelastic solids. Other developments include the assembly of quantum operators from local finite element contributions [7] and the evaluation of stiffness matrix entries using fixed-point arithmetic [8].

For linear elasticity, Suresh [9] exploited periodicity to represent the coupling between displacement components in two dimensions. Sato and Kondo [10] used a factorization of the element stiffness matrix to construct a quantum representation for isotropic elastic solids and examined the recovery of strain energy and displacement. In their investigation of unstructured meshes, Philo et al. [11] showed how strongly the choice of operator representation affects the resources required for a quantum solution. In nearly incompressible elasticity, the approximation of the volume constraint enters at an earlier stage. Even an accurate solution of the discrete displacement equations retains the effect of volumetric locking.

Mesh refinement introduces a related difficulty. Smooth displacement fields extend over many elements, whereas the derivatives of an individual shape function depend on the element size. Multilevel preconditioners represent these two scales of deformation using different grids [12,13]. Deiml and Peterseim [14] developed a quantum realization of the Bramble-Pasciak-Xu preconditioner for scalar elliptic problems. They retained the derivative factors, accounted for the redundancy of the multilevel basis, and recovered a linear functional of the solution. Fressart et al. [15] considered additive Schwarz preconditioning. For reaction and diffusion, Yang et al. [16] obtained a normalization proportional to the square root of the number of levels for the rectangular factor and to the number of levels for its Gram matrix. A different type of coupling arises in incompressible flow. Lyu et al. [17] treated the steady Stokes equations on a staggered grid.

Dutta and Sarkar [18] used penalty springs to enforce compatibility between neighboring elements. On a Cartesian grid clamped on one face, they bounded the normalization of the rectangular energy factor by a constant times the square root of the number of refinement levels. Their condition number estimate is independent of mesh size for fixed elastic moduli. In three dimensions the material factor in this estimate grows without bound as Poisson’s ratio approaches one-half.

In plane strain, introducing pressure to alleviate locking leads to an indefinite system. Since a real matrix multiplied by its transpose is positive semidefinite, the coupled equations no longer admit the same factorization. The question is whether one can retain the square root dependence on the number of levels and still bound the nonzero eigenvalue magnitudes above and away from zero independently of the bulk modulus.

In the present work, the maps from the nodes to the integration points are retained in a first-order form of the mixed equations (Fig. 1). The additional variables at the integration points are related to the strain, the pressure and the residual of the volume constraint. A quadratic basis on the fine grid and bilinear bases on successively coarser grids represent the displacement. Eliminating the additional variables gives the same discrete compliance under the prescribed traction. Thus, a comparison of the first-order formulation with two direct representations of the mixed matrix isolates the effect of forming products of the finite element maps.

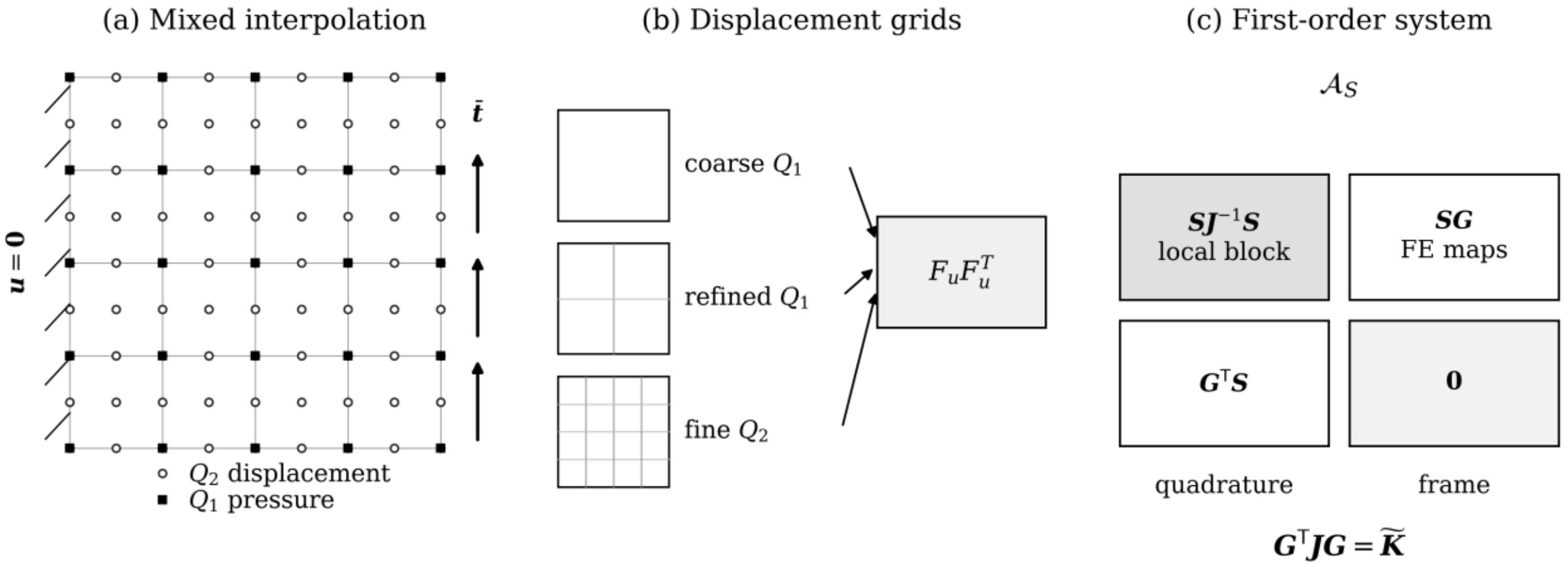

**Fig. 1.** Mixed finite element representation of the clamped square. (a) Displacement and pressure nodes and applied traction. (b) Bilinear grids and the fine quadratic grid used to represent displacement. (c) Coupling of the nodal and quadrature variables in the first-order system.

## 2. Mixed finite element formulation

### *2.1. Governing equations*

Consider an isotropic elastic solid undergoing small deformations in plane strain. The solid occupies the unit square $\Omega$ shown in Fig. 1a. The left edge is fixed, and a uniform vertical traction $e_y = (0,1)^T$ acts on the right edge $\Gamma_t$. The upper and lower edges are traction free, and the body force is zero. Since the response is linear, the unit traction serves to normalize the solution. For a load of amplitude $t_0$, displacements scale with $t_0$ and compliance with $t_0^2$. For Young’s modulus $E_0 > 0$ and Poisson’s ratio $0 < \nu < 1/2$, the Lamé moduli are $\mu = E_0/[2(1 + \nu)]$ and $\lambda = 2\mu\nu/(1 - 2\nu)$.

For a displacement $u$, the infinitesimal strain is $\varepsilon(u) = (\nabla u + \nabla u^T)/2$. Introducing $p = -\lambda \operatorname{div} u$, the in-plane stress can be written as $\sigma = 2\mu\varepsilon(u) - pI$, where $I$ is the identity. As $\lambda$ tends to infinity, $p$ acts as a Lagrange multiplier enforcing zero dilatation. Let $V = \{v \in H^1(\Omega)^2 : v = 0 \text{ on the left edge}\}$ and $Q = L^2(\Omega)$ denote the displacement and pressure spaces, respectively. Multiplication of the equilibrium equation $-\operatorname{div} \sigma = 0$ by $v \in V$ and integration by parts give the displacement equation. Testing the pressure relation with $q \in Q$ completes the weak formulation for $(u, p) \in V \times Q$,

$$
\begin{aligned}
2\mu\big(\varepsilon(u), \varepsilon(v)\big) - (p, \operatorname{div} v) &= \ell(v), \\
-(q, \operatorname{div} u) - \lambda^{-1}(q, p) &= 0.
\end{aligned}
\tag{1}
$$

In Eq. (1), parentheses denote the domain integral of the scalar, vector, or Frobenius product and $\ell(v) = \int_{\Gamma_t} e_y^T v \, \mathrm{d}s$. A constant pressure contributes to the traction on the unconstrained boundary. The mean pressure is therefore part of the solution.

### *2.2. Displacement and pressure interpolation*

Coefficient vectors and matrices have Euclidean and spectral norms, respectively, and field norms are defined by integration over the domain. The square is divided into $n = 2^L$ elements along each edge, where $L \geq 1$ and $h = 1/n$. The displacement and pressure spaces $V_h$ and $Q_h$ consist of continuous biquadratic and bilinear interpolations, respectively, with the displacement fixed along the left edge. The uniform Taylor-Hood inf-sup condition is assumed for zero-mean pressures and displacement tests vanishing on the boundary [1]. For any such pressure $q_0$, the supremum of $(q_0, \mathrm{div}\, v)/\| v \|_{H^1}$ over nonzero fully constrained discrete tests is at least $\beta_0 \| q_0 \|_{L^2}$, where $\beta_0 > 0$ is independent of $h$.

These tests have zero mean dilatation. To account for the mean pressure, consider the admissible displacement $v = (x_1, 0)^T$, where $x_1$ is the horizontal coordinate. Its divergence is unity, so the pressure term in Eq. (1) depends only on the mean pressure. Taking the larger of the two bounds controls the full pressure norm. Since the square is a Lipschitz domain and the fixed boundary has positive length, Korn’s inequality bounds the displacement norm in terms of the strain norm.

Let $u_h$ and $p_h$ denote the nodal displacement and pressure vectors, and let $f$ contain the values of $\ell$ on the free displacement basis. Substitution of the interpolations into Eq. (1) gives

$$K \begin{pmatrix} u_h \\ p_h \end{pmatrix} = \begin{pmatrix} f \\ 0 \end{pmatrix}, \qquad K = \begin{bmatrix} A & B^T \\ B & -\lambda^{-1} M \end{bmatrix}. \tag{2}$$

The three matrices in Eq. (2) can be expressed in terms of the finite element quantities evaluated at the integration points. Let $E, D, W$ evaluate the strain components $\left(\varepsilon_{11}, \varepsilon_{22}, \sqrt{2}\varepsilon_{12}\right)$, the displacement divergence, and the pressure, respectively. Each row is weighted by the square root of the product of the quadrature weight and the absolute Jacobian determinant. The shear weight accounts for the two off-diagonal terms in the strain product. Three Gauss points in each direction integrate the products exactly on the affine square elements, giving

$$A = 2\mu E^T E, \qquad B = -W^T D, \qquad M = W^T W. \tag{3}$$

Equation (3) separates the contributions of the displacement and pressure interpolations. In particular, $D$ and $W$ couple the two fields through their values at a common set of integration points.

### *2.3. Multilevel representation of displacement*

For the square, the units are chosen so that $\mu = 1$ and $1 \leq \lambda \leq \infty$, with $1/\infty = 0$. A smooth displacement can be represented on a grid considerably coarser than the one needed to resolve its local variation. Accordingly, bilinear functions supplement the quadratic basis on grids of spacing $h_j = 2^{-j}, j = 0, \ldots, L - 1$ (Fig. 1b). The matrix $P_j$ interpolates the clamped vector bilinear basis on grid $j$ to the quadratic nodes.

The energy associated with each basis function is given by the corresponding diagonal entry of $A$ or $P_j^T A P_j$. Let the corresponding diagonal matrices be $D_* = \mathrm{diag}(A)$ and $D_j = \mathrm{diag}\left(P_j^T A P_j\right)$. For pressure, the row sums of $M$ define the lumped mass matrix $M_\ell = \mathrm{diag}(M\mathbf{1})$, where $\mathbf{1}$ is the vector of ones. Following the multilevel and auxiliary space approaches [12,13], the displacement and pressure maps are defined by

$$
\begin{aligned}
F_u &= \left[D_*^{-1/2}, P_0 D_0^{-1/2}, \ldots, P_{L-1} D_{L-1}^{-1/2}\right], \\
F_p &= \left[(1/2 + \lambda^{-1}) M_\ell\right]^{-1/2}.
\end{aligned}
\tag{4}
$$

The first block of $F_u$ in Eq. (4) spans the entire free quadratic space. In particular, it can represent the difference between a quadratic displacement and its bilinear interpolant on the grid of spacing $2h$. The energy estimate in Section S2 of the supplementary material shows why this block suffices at the finest level. Since both $D_*^{-1/2}$ and $F_p$ are invertible, the block diagonal matrix $F = \mathrm{diag}(F_u, F_p)$ has full row rank. Several sets of coefficients, referred to here as frame coordinates, can represent the same nodal displacement.

### *2.4. First-order form of the mixed equations*

The products in Eq. (3) map the nodal variables to the integration points and then back to the nodes. The two operations can be separated by introducing the rectangular matrix $G$ and the local material matrix $J$,

$$
G = \begin{bmatrix} \sqrt{2}EF_u & 0 \\ DF_u & 0 \\ 0 & WF_p \end{bmatrix}, \quad
J = \begin{bmatrix} I & 0 & 0 \\ 0 & 0 & -I \\ 0 & -I & -\lambda^{-1}I \end{bmatrix}, \quad
J^{-1} = \begin{bmatrix} I & 0 & 0 \\ 0 & \lambda^{-1}I & -I \\ 0 & -I & 0 \end{bmatrix}.
\tag{5}
$$

In Eq. (5), the strain rows give $F_u^T A F_u$, the cross terms couple the divergence and pressure, and the pressure rows give the negative mass term. Thus $G^T J G = F^T K F = \widetilde{K}$. Let $S = \mathrm{diag}(s_\varepsilon I, s_d I, s_p I)$ scale the three fields by fixed positive factors. The transformed displacement load is $g = F_u^T f$. The corresponding load vectors are $b = (g, 0)^T$ in displacement and pressure coordinates and $a = (0, b)^T$ after introducing the quadrature variables $y$. With $x = (x_u, x_p)^T$ denoting the frame coordinates, the first-order equations in Fig. 1c take the form

$$
\mathcal{A}_S z = -a, \qquad
\mathcal{A}_S = \begin{bmatrix} SJ^{-1}S & SG \\ G^T S & 0 \end{bmatrix}, \qquad
z = \begin{pmatrix} y \\ x \end{pmatrix}.
\tag{6}
$$

Eliminating $y = -S^{-1}JGx$ from Eq. (6) gives $-\widetilde{K}x = -b$. Since $F^T$ is injective, $Fx = (u_h, p_h)^T$ satisfies Eq. (2). At equilibrium, the two sets of integration point quantities are related by

$$
Gx = \begin{bmatrix} \sqrt{2}Eu_h \\ Du_h \\ Wp_h \end{bmatrix}, \qquad
Sy = -JGx = \begin{bmatrix} -\sqrt{2}Eu_h \\ Wp_h \\ Du_h + \lambda^{-1}Wp_h \end{bmatrix}.
\tag{7}
$$

The last component of $Sy$ in Eq. (7) is the residual of the volume constraint at the integration points, including the quadrature weights. The pressure equation requires $W^T(Du_h + \lambda^{-1}Wp_h) = 0$. Thus even at incompressibility the dilatation can differ from zero at an integration point while its projection onto the pressure space vanishes. The reciprocal of $\lambda$ enters the local matrix $J$ and the pressure scaling $F_p$ in Eq. (4). The scalar factor multiplying $M_\ell^{-1/2}$ in $F_p$ tends to $\sqrt{2}$ in this limit.

Denote the quadrature and frame coordinate spaces by $Y$ and $X$, respectively. The null space of $\mathcal{A}_S$ consists of $\{0\} \oplus \mathrm{ker} F$, and the load belongs to its orthogonal complement $Y \oplus \mathrm{range}(F^T)$. On this subspace the magnitudes of the eigenvalues of $\mathcal{A}_S$ are bounded above and away from zero independently of $h$ and $\lambda$. Section S3 gives the proof using the mixed stability condition and the displacement estimate in Section S2.

The nonuniqueness of the frame coordinates has no effect on the work of the applied load. The invertibility of $K$ and the injectivity of $F^T$ give $\ker \widetilde{K} = \ker F$. Since $b = F^T(f, 0)^T$ is orthogonal to this kernel, both $x = \widetilde{K}^\dagger b$ and the frame part of $z = -\mathcal{A}_S^\dagger a$ give the same work $a^T z = b^T x$. Here the dagger denotes the Moore-Penrose inverse and the compliance is

$$\mathcal{C} = f^T u_h = g^T x_u = b^T \widetilde{K}^\dagger b = -a^T \mathcal{A}_S^\dagger a. \tag{8}$$

Testing Eq. (1) with the discrete solution gives $\mathcal{C} = u_h^T A u_h + \lambda^{-1} p_h^T M p_h$. The square admits a useful lower bound on this work. The field $v = (0, x_1)^T$ belongs to every displacement space considered here, vanishes at the clamp, and has zero divergence. Its work under the unit traction is $\ell(v) = 1$, and its two shear strain components are each $1/2$. Consequently $2\big(\varepsilon(v), \varepsilon(v)\big) = 1$ on the unit square. Testing the first equation with this field and applying the Cauchy-Schwarz inequality in the strain energy inner product gives $1 = \ell(v)^2 \leq u_h^T A u_h \leq \mathcal{C}$. This bound holds at every mesh size, including the incompressible limit. It permits the measurement tolerance for Eq. (8) to be set before solving the discrete equations.

## 3. Quantum representation of the mixed equations

### *3.1. Normalization of the finite element operator*

Each nonzero entry in a displacement map in Eq. (5) relates a nodal displacement to a strain or dilatation at an integration point. For a given basis function, the circuit prepares a superposition of the integration points in its support. In the reverse direction it prepares the basis functions contributing to an integration point. The product of the amplitudes assigned to a common node and integration point, multiplied by a signed rotation amplitude, determines the matrix entry (Fig. 2). Section S4 specifies the basis states and these amplitudes.

Let $P_X$ and $P_Y$ denote the orthogonal projectors onto the two disjoint sets of computational basis states representing the frame coordinates and the quadrature variables. With $P = P_Y + P_X$, the range of the combined projector is identified with $Y \oplus X$. A unitary matrix $U$ provides a block encoding of Eq. (6) with normalization $\alpha$ if

$$PUP|_{\mathrm{range}(P)} = \mathcal{A}_S/\alpha. \tag{9}$$

Equation (9) relates the spectrum of the finite element system to the amplitudes available to the quantum algorithm. If $\sigma_{\min}^+$ is the smallest nonzero eigenvalue magnitude of $\mathcal{A}_S$, the corresponding magnitude in the projected operator is $\sigma_{\min}^+/\alpha$. The effect of refinement on this ratio can be determined directly from the element interpolation.

For a quadratic element on the uniform grid, the local contribution depends on the position of the node and the integration point within the element and on the number of elements sharing the node. For a bilinear function on a coarser grid, the position of the fine element within its parent also enters the calculation. The derivative of a bilinear function is constant in the direction of differentiation and varies linearly in the transverse direction. This linear dependence allows the circuit to evaluate the transverse coordinate by weighting the binary digits of the fine element index according to their place values. Section S4 derives the amplitudes for each interpolation.

Denote the strain, divergence, and pressure rows of $G$ by $G_i$, $i = \varepsilon, d, p$, and their fine grid normalizations by $\beta_i$. Each column of $F_u$ belongs to a single grid. For a given quadrature row, the amplitude assigned to a grid is proportional to the normalization of its map. Each bilinear grid contributes a factor of 4 for strain and $\sqrt{8}$ for divergence. The sum of the squared amplitudes is unity. Hence the normalizations satisfy

$$\alpha_\varepsilon^2 = \beta_\varepsilon^2 + 16L, \qquad \alpha_d^2 = \beta_d^2 + 8L, \qquad \alpha_p = \beta_p. \tag{10}$$

Only the fine grid contributes to the pressure normalization in Eq. (10). Since the three quadrature fields occupy orthogonal sets of states, their combined normalization is $\alpha_G = (\sum_i s_i^2 \, \alpha_i^2)^{1/2}$. Assigning an amplitude $s_i\alpha_i/\alpha_G$ to field $i$ and using the adjoint for the reverse operation gives the projected matrix

$$\frac{1}{\alpha_G}\begin{bmatrix} 0 & SG \\ G^T S & 0 \end{bmatrix}. \tag{11}$$

The remaining term in Eq. (6), $H = SJ^{-1}S$, acts locally on the quadrature variables. Its normalization is $\alpha_J = \| H \|_2$, the largest singular value of $H$. A selector with amplitudes $\sqrt{\alpha_J/\alpha}$ and $\sqrt{\alpha_G/\alpha}$ combines the local operation and Eq. (11), where $\alpha = \alpha_J + \alpha_G$. Reversing the selector preparation and projecting onto its initial state weights each operation by the square of its amplitude. Their sum gives Eq. (9).

For fixed positive field scales, the local contribution remains bounded as $\lambda$ increases. Equation (10) shows that the displacement contribution to $\alpha_G^2$ increases by the same amount with each refinement. Thus the normalization grows as $\sqrt{L}$, although the nonzero spectrum of the first-order system remains bounded. In the circuit implementation, the selector and field indices are decoded once, allowing the operations for each field to share a single control.

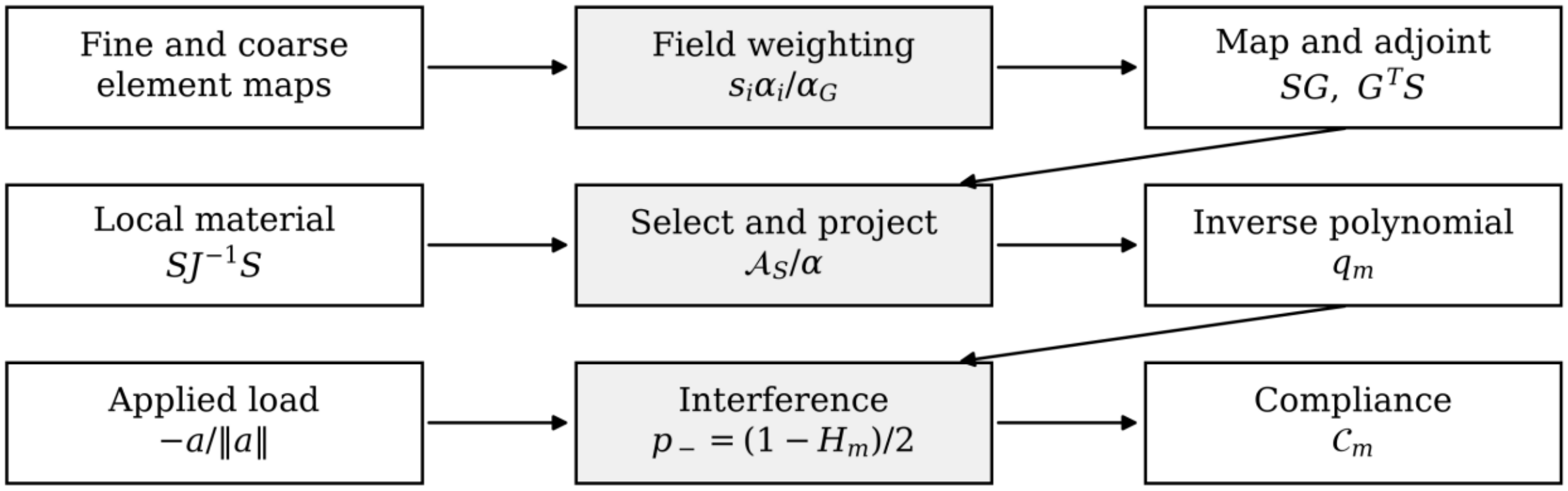

**Fig. 2.** Representation of the finite element maps and calculation of compliance. The strain, divergence, and pressure maps enter the off-diagonal blocks of Eq. (6). The local material term completes the operator used in the polynomial approximation of the inverse.

### *3.2. Effect of eliminating the integration point variables*

For a fixed mesh, interpolation and multilevel basis, eliminating the integration point variables in Eq. (6) gives the mixed system $\widetilde{K}x = b$. One way to encode $\widetilde{K} = G^T J G$ is to apply the encoding of $G$, the local material operation and the adjoint of the first encoding in succession. With separate work registers, the projected product has the product of the three normalizations [19]. Setting $S = I$ in the rectangular map of Eq. (11) gives the normalization of $G$. Forming the displacement, coupling and pressure blocks separately reduces the normalization. The normalizations of the full product and of the separate blocks are $\alpha_{\text{prod}}$ and $\alpha_{\text{blk}}$, respectively, with

$$\alpha_{\text{prod}} = \| J \|_2 \sum_i \alpha_i^2, \qquad \alpha_{\text{blk}} = \left\| \begin{bmatrix} \alpha_\varepsilon^2 & \alpha_d \alpha_p \\ \alpha_d \alpha_p & \lambda^{-1} \alpha_p^2 \end{bmatrix} \right\|_2 . \tag{12}$$

The entries in the small matrix in Eq. (12) are the normalizations of the four blocks of $\widetilde{K}$. Section S4.5 gives the amplitudes that combine these blocks. In both constructions the displacement block requires two applications of the strain map, one in each direction. Its contribution $\alpha_\varepsilon^2$ grows linearly with $L$. Since $\| J \|_2$ is bounded and each entry in Eq. (12) grows at most linearly, both direct normalizations are proportional to $L$. To compare their constants, $\alpha_{\text{blk}}$ is bounded by the largest row sum of the nonnegative matrix. Using $2\alpha_d \alpha_p \leq \alpha_d^2 + \alpha_p^2$, $\lambda^{-1} \leq 1$, and $\alpha_\varepsilon \geq \alpha_p$ from Section S4, both row sums are smaller than $\sum_i \alpha_i^2 \leq \alpha_{\text{prod}}$.

For a symmetric matrix, the inverse gap after normalization is the normalization divided by the smallest nonzero eigenvalue magnitude. Section S3 bounds this magnitude above and away from zero for both $\widetilde{K}$ and $\mathcal{A}_S$. The inverse gap therefore grows as $L$ for the two direct encodings in Eq. (12) and as $\sqrt{L}$ for the first-order system. These rates describe the encodings constructed from the maps in Eq. (10).

### *3.3. Compliance under a prescribed traction*

The work in Eq. (8) depends on the magnitude of the displacement. To see how normalization affects this quantity, consider the minimum norm solution $z = -\mathcal{A}_S^\dagger a$. Let $p_X = \| x \|_2^2 / \| z \|_2^2$ denote the probability of obtaining the frame coordinates on measuring the solution state, and let $\eta_X = b^T x / (\| b \|_2 \| x \|_2)$ denote the overlap of the normalized load and frame coordinates. The compliance is then $\mathcal{C} = \| a \|_2 \| z \|_2 \sqrt{p_X} \eta_X$. The normalized work $\eta = \sqrt{p_X} \eta_X$ accounts for the fraction of the solution in the frame coordinates and its alignment with the applied load.

Sato and Kondo [10] express the elastic strain energy as one-half of the load paired with the action of the displacement stiffness pseudoinverse on that load (their equation 114). Hölscher et al. [20] computed compliance in structural topology optimization by approximating the inverse of the displacement stiffness matrix and estimating the resulting amplitude. In their numerical example, they simulated the inversion and the measurement in two stages.

For the present linear problem the compliance is twice the strain energy. Equation (8) expresses this work using the transformed load and the inverse on the nonzero spectrum of the mixed first-order system. The minus sign follows from the elimination in Eq. (6). Let $r = -a / \| a \|_2$, and let $q_m$ be a bounded odd polynomial approximating $\gamma / t$ for $\delta \leq |t| \leq 1$, where $\gamma > 0$ is a known scale and $\delta$ is the normalized cutoff. For a real symmetric matrix, the left and right singular vectors corresponding to a nonzero eigenvalue $\xi$ differ by its sign. Quantum singular value transformation (QSVT) therefore gives $\text{sign}(\xi) q_m(|\xi|) = q_m(\xi)$ [19]. The polynomial in Section S6 vanishes at zero and is positive for $0 < t \leq 1$.

Substitution of the polynomial approximation into Eq. (8) gives the following relation between the quantum expectation $H_m$ and the approximate compliance $\mathcal{C}_m$,

$$H_m = r^T q_m(\mathcal{A}_S / \alpha) r, \qquad \mathcal{C}_m = -\frac{\| a \|_2^2}{\alpha \gamma} H_m. \tag{13}$$

The two factors of $r$ in Eq. (13) account for the squared load norm, while the inverse of the normalized eigenvalue $\xi/\alpha$ introduces the factor $\alpha$. Since the load is orthogonal to the null space, the value of the polynomial at zero gives no contribution to the work of the exact discrete system. The load norm follows from integration of the traction along the right edge (Section S5). Thus Eq. (13) requires a single expectation and eliminates the separate measurements of $\| z \|_2$ and $p_X$.

In the interference measurement the unchanged load state is combined with the transformed state. The selector for the two phase sequences implementing the real polynomial remains coherent throughout this operation (Section S6). The probability $p_-$ of the minus outcome is $(1 - H_m)/2$, so that

$$\mathcal{C}_m = \frac{\| a \|_2^2}{\alpha\gamma}(2p_- - 1). \tag{14}$$

Equation (14) relates the work to the departure of the measured probability from one-half. The smaller this difference, the more precisely the probability must be determined for a given relative error in the work. For a prescribed relative error $\epsilon$, the lower bound in Section 2.4 allows an absolute error of $\epsilon$ in the nondimensional work. Half of this tolerance is assigned to the operator and inverse approximations. The other half sets the precision of amplitude estimation [21] and, for a given cutoff, the number of controlled applications of the operator (Section S6).

## 4. Results

### *4.1. Effect of the volume constraint on compliance*

The Cook panel in Fig. 3 deforms in shear under a uniform vertical traction on the right edge with the left edge fixed. For the same mesh, biquadratic displacement interpolation and quadrature rule, the displacement and mixed formulations differ in the way the volume constraint is imposed (Section S1).

At moderate compressibility, both formulations give nearly the same compliance. As Poisson’s ratio approaches one-half, the displacement formulation becomes increasingly stiff (Fig. 3c). For instance, at $\nu = 0.499999$ and 16 elements per edge, independent interpolation of the pressure reduces the relative error in compliance from 2.0% to 0.22%. The reference is the mixed solution with 96 elements per edge. Further refinement to 128 elements per edge changes the reference compliance by only 0.0095% (Table S1).

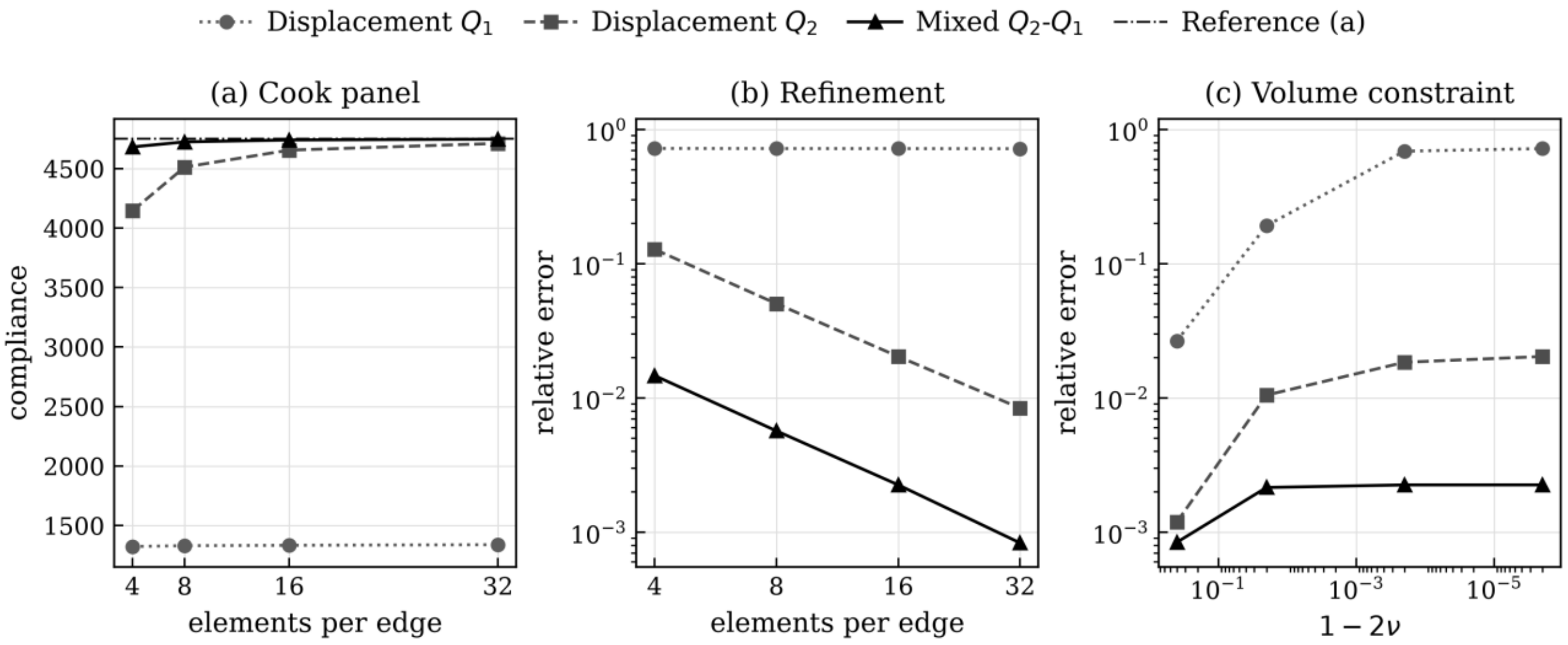

**Fig. 3.** Cook panel response. (a) Compliance and (b) relative error with mesh refinement at a Poisson’s ratio of 0.499999. (c) Relative error as the incompressible limit is approached with 16 elements per edge. The reference is the mixed solution with 96 elements per edge at each Poisson’s ratio.

### *4.2. Compliance and spectrum of the clamped square*

The clamped square exhibits the same tendency to lock as the Cook panel (Figs. 4a and 4b). For the square, the variation in compliance can be related to the spectrum of the mixed equations as $\lambda$ increases from unity to the incompressible limit at fixed shear modulus and field scales. At each value of $\lambda$, refinement from 64 to 128 elements per edge changes the mixed compliance by less than 0.025%. The finer mesh serves as the reference in Fig. 4 (Section S7).

At $\lambda = 10^6$ and 16 elements per edge, the displacement formulation underestimates the work by 1.9%. With independent pressure interpolation, this difference decreases to 0.21%. As $\lambda$ increases further, the mixed compliance approaches a finite value and the smallest nonzero eigenvalue magnitude of the first-order system remains separated from zero (Table S2).

The fine grid basis already spans the biquadratic displacement space. Thus, adding the auxiliary grids leaves the work unchanged. Their effect on the spectrum becomes apparent upon refinement (Fig. 4c).

At incompressibility, refinement from 2 to 16 elements per edge reduces the gap by a factor of about 63 with the diagonally scaled fine basis alone. With the auxiliary grids, the gap decreases from 0.064 to 0.058. Each additional grid increases the normalization in Eq. (10). The normalized inverse gap $\alpha/\sigma_{\min}^{+}$ increases from 85 to 150 with the auxiliary grids, compared with 250 to 16,000 with the fine grid alone (Fig. 4d).

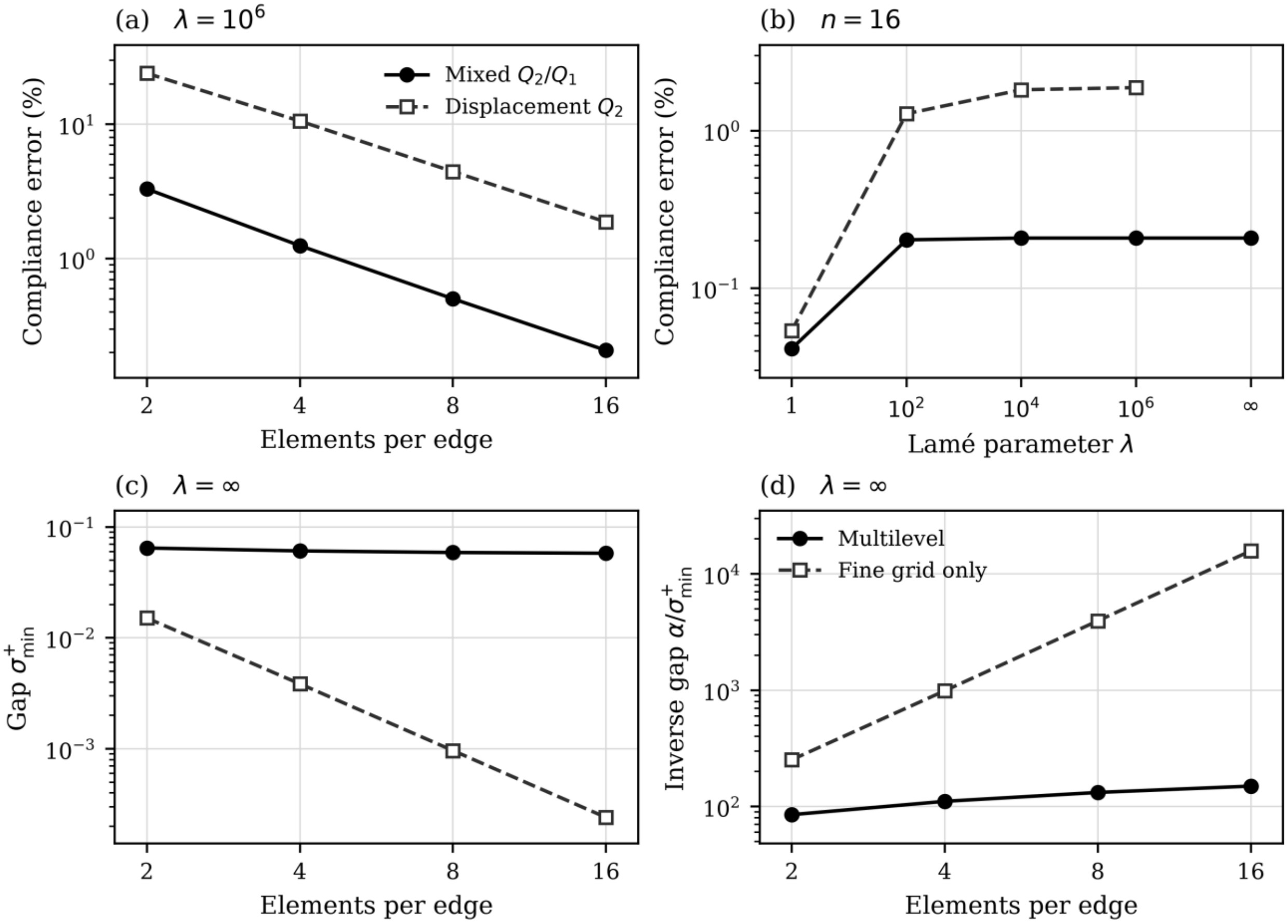

**Fig. 4.** Clamped square under unit vertical traction. Relative error in compliance with (a) mesh refinement and (b) increasing volume constraint. In the incompressible limit, (c) the smallest nonzero eigenvalue magnitude and (d) its reciprocal after normalization are shown for two representations of the same mixed system.

Eliminating the integration point variables increases the smallest nonzero eigenvalue magnitude on every mesh in Table 1. The normalization increases by a larger factor because the displacement block contains a product of the element maps. Thus, the first-order system has the smaller inverse gap after normalization. On the finest mesh, setting all three field scales to unity increases this inverse gap from 150 to 180, still well below the value of 880 obtained by forming the blocks separately.

**Table 1.** Clamped square at incompressibility with the same multilevel displacement basis. The first two columns after $n$ give the unnormalized gaps for $\widetilde{K}$ and $\mathcal{A}_S$. The last three give the inverse gaps after normalization by the full product, the separate blocks and the first-order construction, respectively.

| $n$ | $\widetilde{K}$ gap | $\mathcal{A}_S$ gap | Full product | Separate blocks | First order |
| --- | --- | --- | --- | --- | --- |
| 2 | 0.10 | 0.064 | 450 | 290 | 85 |
| 4 | 0.095 | 0.061 | 730 | 490 | 110 |
| 8 | 0.091 | 0.059 | 1,000 | 680 | 130 |
| 16 | 0.089 | 0.058 | 1,300 | 880 | 150 |

The difference in normalization arises from the strain energy term. In $\tilde{K}$ the strain map occurs twice, once on each side of the energy product. In $\mathcal{A}_S$ the map and its transpose enter separate off-diagonal blocks. Retaining the strain and the other integration point variables increases the dimension of the system from 2,601 to 14,121 for 16 elements per edge. The cost of applying this larger operator depends on how the individual maps are implemented.

### *4.3. Influence of coordinate precision on the work*

The bilinear functions in the auxiliary grids depend on the transverse location of the integration point. Rounding this coordinate changes the derivatives of fields with a nonzero mixed second derivative. A uniform shear field, for instance, is unaffected. Consequently, some combinations of coarse and fine displacements that cancel before rounding continue to cancel exactly. Section S6 gives a bound on the number of independent directions that can move away from zero.

The load has a small projection onto the modes near zero (Fig. S1a). For $\lambda = 10^6$ and eight elements per edge, the error in the work initially decreases with increasing precision of the three transverse coordinates (Fig. S1b). With further increases in precision the error rises toward the value obtained with floating-point coordinates. Thus, the error due to rounding can partially offset the error in the polynomial approximation of the inverse.

For the 12 fractional bits used in both circuits, rounding the coordinates has a greater influence on the work than replacing the cutoff inverse by the polynomial (Table S3). Rounding changes only the constants that specify the rotations, so the same rotation model applies to both circuits.

### *4.4. Operator representation and precision of the compliance measurement*

The work and the interference probability depend on the eigenvalues and the projection of the load onto each mode. After multiplication by $\alpha$, the projected operator agrees entry by entry with the independently assembled matrix for the rounded coordinates to within $10^{-12}$. The projection uses the action of the circuit on each signal basis vector before gate decomposition (Section S7.2).

Several operations on an element depend on the same selector bit and two field bits. Decoding these bits once allows the operations within each field to share a common control. On the $2 \times 2$ mesh this reduces the number of controlled-NOT (CX) gates from 7.1 million with direct controls to 2.5 million without changing the projected matrix (Fig. 5a).

**Table 2.** Circuit size and normalization for one operator application before routing. The qubit count includes the selector and work registers.

| Elements per edge | Qubits | CX gates (millions) | Depth (millions) | $\alpha$ |
| --- | --- | --- | --- | --- |
| 2 | 66 | 2.5 | 4.8 | 5.5 |
| 4 | 72 | 2.6 | 4.8 | 6.7 |

With shared controls, one application of the operator requires nearly the same number of gates on both meshes (Table 2). The number of applications, in turn, depends on the precision required to distinguish the interference probability from one-half (Fig. 5b). On the $4 \times 4$ mesh, $p_-$ differs from one-half by only 0.025 (Eq. (14)).

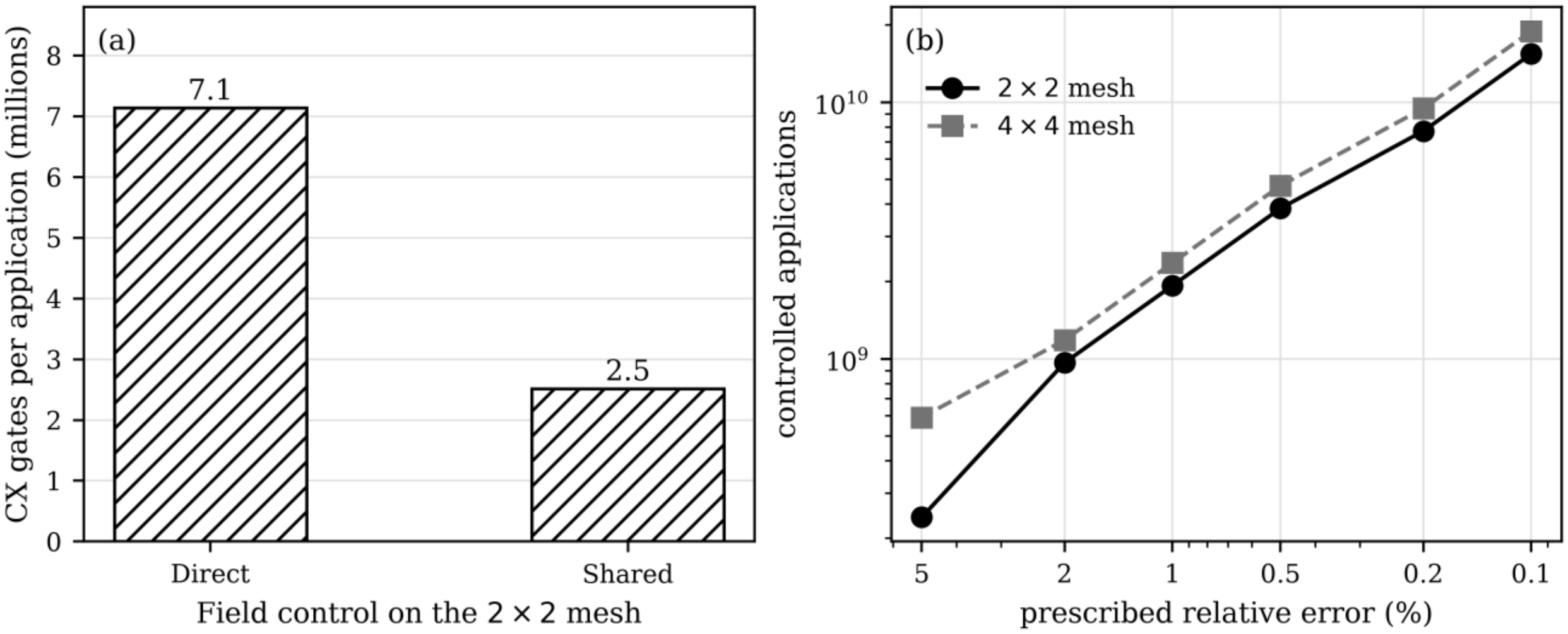

**Fig. 5.** Computational requirements for the clamped square. (a) Compiled CX count with direct and shared controls on the same mesh. (b) Estimated controlled operator applications for a specified relative tolerance in the discrete work, using $\mathcal{C}_b = 1$ and $\tau = 0.05$.

The uniform shear field in Section 2.4 sets the absolute tolerance on the work before the solution is known. With the field scales fixed at their values on the coarsest mesh, both cutoffs lie below the smallest nonzero eigenvalue magnitude of the exact operator. The work calculated with the rounded operator includes the contribution of the modes shifted away from zero (Section S7.2).

For a 1% relative tolerance in the discrete compliance and $\mathcal{C}_b = 1$, Eq. (S14) gives an estimated $1.9 \times 10^9$ and $2.4 \times 10^9$ controlled applications on the two meshes in Table 2, respectively, assuming ideal phases and reflections. Halving the cutoff approximately quadruples both estimates since the polynomial degree and the number of phase samples nearly double (Table S6).

On the two coarsest meshes, the change in work with mesh refinement alone exceeds this tolerance. At $\lambda = 10^6$, these meshes underestimate the work by 3.3% and 1.2% relative to the mixed solution with 128 elements per edge. With eight elements per edge, the difference falls to 0.50%. On this mesh the simulation of the phase rotations uses the assembled matrix with rounded coordinates. For $\tau = 0.05$, the combined difference from the refined solution, including inversion and ideal measurement, is at most 0.72% with at least 99% probability (Table S7).

### *4.5. Classical solution of the mixed equations*

The choice of displacement preconditioner also affects the convergence of the classical minimum residual (MINRES) method. For Eq. (2), the inverse preconditioner $FF^T$ uses the same multilevel displacement basis and lumped pressure scaling as the first-order formulation. Replacing only the displacement block by one algebraic multigrid cycle reduces the number of iterations on every mesh (Table S8). For 9,409 unknowns, the iteration count decreases from 403 to 112 at the same stopping tolerance. The relative difference in the work remains below $10^{-9}$ on all three meshes.

## 5. Discussion

For a given deformation, the energy associated with dilatation in a displacement formulation increases in proportion to $\lambda$. In the mixed formulation, Eq. (1) relates pressure to the projection of the dilatation onto the pressure space. This difference accounts for the separation of the two curves for biquadratic displacement in Figs. 3c and 4b as the material approaches incompressibility. Increasing the accuracy of the linear solve alone would leave this difference unchanged.

The pressure interpolation also affects the representation of the operator. In Eq. (5), the pressure and dilatation at each integration point are coupled through a local matrix in which $\lambda$ enters through its reciprocal. Both this matrix and the factor multiplying the lumped pressure mass in Eq. (4) remain bounded at incompressibility. The lower bound on the nonzero spectrum of the full system follows from the compatibility of the displacement and pressure spaces and the energy equivalence of the multilevel representation. Both properties enter the argument in Section S3.

The role of the auxiliary grids is most readily seen by considering a smooth displacement. Its variation over several elements can be represented on a coarse grid with a bounded coefficient norm. In the circuit, each grid must also be assigned sufficient amplitude to reproduce the derivative of its basis functions. The derivative scale and the integration weight cancel the dependence of the individual normalization on the grid spacing. As a result, every additional grid makes the same contribution to the squared normalization in Eq. (10). This accounts for the gradual increase in the inverse gap in Fig. 4d despite the small change in the unnormalized gap in Fig. 4c.

The scalar elliptic problem provides a useful comparison. Forming a Gram matrix from two derivative maps multiplies their normalizations [14,16]. For a displacement formulation of elasticity, the strain energy likewise admits a rectangular factorization [18]. In the mixed formulation the pressure couples two different maps. Here the coupling between pressure and dilatation contributes a term proportional to $\sqrt{L}$ in the block construction of Eq. (12), since only the displacement uses the auxiliary grids. The strain energy product alone introduces the linear dependence on $L$. This explains why combining the blocks separately reduces the normalization but leaves its order unchanged (Table 1).

For the applied traction, the same load state enters both sides of the quadratic form in Eq. (8). This property permits a calculation of the work without recovering the displacement at every node. The precision of that calculation depends on how much the interference probability changes with the work. Reducing the cutoff extends the interval over which the inverse must be approximated. It also reduces the scale of the bounded polynomial and brings the interference probability closer to one-half. The degree of the polynomial and the number of phase samples consequently increase together (Table S6).

Sharing the controls among the element operations reduces the gate count for each application of the operator while leaving the interference probability unchanged. The distinction between the two costs in Fig. 5 is particularly relevant for a single load, for which the classical solution gives the work directly through the nodal forces and displacements.

The element geometry enters this analysis in two places. The Jacobian determines the transformation of the basis derivatives and the weights used to integrate their products. On the Cartesian square considered in Figs. 4 and 5, both quantities follow from the grid spacing. On the tapered Cook panel they vary within an element. A quantum representation of the mapped panel would consequently require the local Jacobian in the calculation of the incidence amplitudes and the basis energies.

## 6. Conclusions

In this work, a first-order form of the mixed finite element equations was developed for nearly incompressible elasticity. Interpolating the pressure independently of the displacement reduces the artificial stiffness of both the Cook panel and the clamped square. For the square, the inf-sup condition and the multilevel displacement representation bound the nonzero eigenvalue magnitudes above and away from zero independently of mesh size and bulk modulus. The work of the applied traction is unchanged by elimination of the integration point variables. The dependence of the normalized inverse gap on the number of auxiliary grids changes from $\sqrt{L}$ to $L$ for the direct constructions examined here.

For the prescribed traction, uniform shear gives a lower bound on the work on every mesh. This bound sets the measurement precision before the displacement is known. For the nearly incompressible square, the change in compliance with refinement alone exceeds the prescribed tolerance of 1% on the two coarsest meshes. With eight elements per edge, the combined bound relative to the refined solution falls within this tolerance even after accounting for coordinate rounding, inversion and ideal measurement.

## Supplementary material

The supplementary material gives the stability proofs, the construction of the finite element maps, and the error estimates for compliance. It also includes the mesh refinement and circuit calculations.

## Data availability

Data will be made available on request.

## Declaration of competing interest

The author declares that he has no known competing financial interests or personal relationships that could have appeared to influence the work reported in this paper.

## Acknowledgements

KS acknowledges the support of the National Science Foundation under the Internal Research and Development Program. KS also acknowledges ASU Research Computing Core Facility for providing computational resources that have contributed to the research results reported within this paper.

## Author biography

Kiran Solanki is a professor of mechanical engineering at Arizona State University, where he leads the Multiphysics Lab. At the U.S. National Science Foundation, he serves as Program Director for Mechanics of Advanced Materials Systems (MAMS) and Lead Program Director for Advanced Manufacturing, Design, and Operations (AMDO). He earned his Ph.D. from Mississippi State University in 2008. His group combines experiments with multiscale modeling techniques to study how materials behave in extreme environment. An ASME Fellow and a 2025 TMS Brimacombe Medalist, Solanki also recipient of the U.S. Army Research Laboratory’s 2026 Honorary Award for Seminal Work.

*Supplementary material*

# A locking-robust quantum finite element formulation for nearly incompressible elasticity

**K. Solanki**[a,*]

[a] *School for Engineering of Matter, Transport and Energy*
*Arizona State University, PO Box 876106, Tempe, AZ 85287-6106, USA*
[*] *Corresponding author* Kiran Solanki (knsolank@asu.edu)

## S1. Compliance of the Cook panel

The Cook panel in Fig. 3 is in plane strain with $E_0 = 1$ and a uniform vertical traction of unit magnitude on the right edge. The left edge is fixed and the remaining edges are traction free. The vertices in nondimensional coordinates are $(0,0)$, $(48,44)$, $(48,60)$ and $(0,44)$. A bilinear mapping of the uniformly subdivided reference square gives the same mesh for all three interpolations. The displacement formulation uses bilinear or biquadratic displacements and the mixed formulation pairs biquadratic displacements with continuous bilinear pressure. All element integrals use three Gauss points in each direction.

The error in Fig. 3c is the absolute difference in compliance relative to the mixed solution with 96 elements per edge at each Poisson’s ratio, $\nu = 0.3,0.49,0.4999$ and $0.499999$. At the largest Poisson’s ratio, further refinement to 128 elements per edge changes the compliance by 0.0095% (Table S1).

**Table S1.** Cook panel at $\nu = 0.499999$. Differences in compliance are measured from the mixed solution with 128 elements per edge ($\mathcal{C} \approx 4751$).

| Elements per edge | Absolute difference | Relative difference |
| --- | --- | --- |
| 48 | 2.4 | 0.050% |
| 64 | 1.4 | 0.029% |
| 96 | 0.45 | 0.0095% |
| 128 | 0 | 0 |

## S2. Stability of the displacement representation

The finest bilinear grid in Eq. (4) of the main text has a spacing of $2h$. The displacement estimate must therefore account for the part of the quadratic field that varies within a patch of four fine elements. The multilevel decomposition of [1,2] applies to the bilinear interpolant, leaving the quadratic remainder to be estimated separately. Here $\lesssim$ denotes a bound up to a constant independent of $L, \lambda$, and $\asymp$ denotes both inequalities. For matrices the inequalities refer to quadratic forms.

For a scalar continuous bilinear function $v_j$ on grid $j$, let $\| v_j \|_0$ denote its $L^2$ norm and $|v_j|_1 = \| \nabla v_j \|_0$. On an element of side $h_j$, rescaling to a unit square gives a squared mass norm equivalent to $h_j^2$ times the sum of squared nodal values. The squared gradient norm is bounded by the same sum without $h_j^2$. This follows from equivalence of norms on the reference polynomial space and boundedness of differentiation there. Every node belongs to at most four elements. The same

argument applies to the fine quadratic space. Each vector basis energy is a positive number from a fixed set, since the Jacobian area cancels the squared derivative scale in two dimensions.

For $j \le k$, integration by parts on grid $j$ reduces the gradient product to edge contributions because the Laplacian of a bilinear function vanishes on each square. On the union of coarse edges, including boundary edges, the squared norm of the normal derivative jumps of $v_j$ is bounded by a constant times $h_j^{-3} \parallel v_j \parallel_0^2$. The reference edge trace contributes $h_j^{-1}$ relative to area and differentiation contributes $h_j^{-2}$. Each boundary normal derivative enters once. The squared trace of $v_k$ on the same edges is bounded by a constant times $h_k^{-1} \parallel v_k \parallel_0^2$ by summing over the fine edges they contain. Consequently,

$$\left|\left(\nabla v_j, \nabla v_k\right)\right| \lesssim 2^{-(k-j)/2} \left(h_j^{-1} \parallel v_j \parallel_0\right)\left(h_k^{-1} \parallel v_k \parallel_0\right). \tag{S15}$$

Applying the Cauchy-Schwarz inequality in Eq. (S15) at each level separation and summing the geometric series bounds the squared gradient norm of the sum by $\sum_j h_j^{-2} \parallel v_j \parallel_0^2$ up to a constant. The fine quadratic function can be added separately using its inverse estimate and the squared triangle inequality.

For the reverse estimate, let $w$ be the bilinear interpolant of the clamped quadratic displacement component $v$ at the corners of each square of side $2h$. On a reference patch of four quadratic elements, interpolation preserves constants. Its gradient and the interpolation remainder in mass norm are bounded by the gradient seminorm on the finite dimensional space modulo constants. Scaling this estimate and summing over the patches gives

$$|w|_1 + h^{-1} \parallel v - w \parallel_0 \lesssim |v|_1. \tag{S16}$$

Equation (S16) bounds the cost of the fine quadratic remainder. To decompose $w$, let $\Pi_j$ be the $L^2$ projection onto the clamped bilinear space at level $j$, and set $\Pi_{-1} = 0$. Then $w = \sum_{j=0}^{L-1} \left(\Pi_j - \Pi_{j-1}\right) w$. Extend $w$ by odd reflection at the clamp, even reflection at the opposite edge and even reflection across the horizontal edges. This gives a periodic $H^1$ function with periods 4 and 2, zero mean and squared gradient norm eight times the original. Group its Fourier modes by angular wave number magnitude in $[2^k, 2^{k+1})$, $k \ge 0$. The smallest nonzero frequency is $\pi/2$. Denote the restrictions of these sums by $w_k$. Each frequency band preserves reflection symmetry and vanishes at the clamp. Parseval’s identity and the same reflection factors give $\sum_k 2^{2k} \parallel w_k \parallel_0^2 \lesssim |w|_1^2$.

For $k < j$, best approximation and bilinear interpolation on level $j - 1$ bound the projection difference by a constant times $h_j^2 2^{2k} \parallel w_k \parallel_0$. Here the interpolation estimate follows by subtracting an affine function on the reference square, using bounded point evaluation on $H^2$ in two dimensions and the second-order Poincaré inequality modulo affine functions, then rescaling. The band has second derivatives bounded in mass norm by a constant times $2^{2k} \parallel w_k \parallel_0$. For $k \ge j$ use contractivity of the nested projection difference. When $j = 0$ the contractivity estimate applies to every band. In both cases, after multiplication by $h_j^{-1}$, summation over the frequency bands gives

$$h_j^{-1} \parallel \left(\Pi_j - \Pi_{j-1}\right) w \parallel_0 \lesssim \sum_{k \ge 0} 2^{-|j-k|} \, 2^k \parallel w_k \parallel_0. \tag{S17}$$

Since the weights in Eq. (S17) form a summable sequence, the triangle inequality in the sequence norm over $j$ bounds the squared decomposition cost by a constant times $|w|_1^2$. Applying the estimate to both components and using Korn’s inequality relates this cost to the strain energy. For nodal vector $v_h$, minimizing the squared Euclidean coefficient norm subject to $F_u c = v_h$ gives the minimizer $c = F_u^T (F_u F_u^T)^{-1} v_h$ by orthogonality to the kernel. The two bounds and the diagonal energy equivalence now give

$$v_h^T (F_u F_u^T)^{-1} v_h = \min_{F_u c = v_h} \| c \|_2^2 \asymp v_h^T A v_h. \tag{S18}$$

## S3. The indefinite system and its kernel

Let $Z = BA^{-1}B^T + \lambda^{-1}M$ and $\mathcal{P} = \mathrm{diag}(A, Z)$. For pressure coefficient vector $q_h$, the quadratic form of the first term in $Z$ is the supremum of $(q_h^T B v_h)^2/(v_h^T A v_h)$ over nonzero displacement vectors, by Cauchy-Schwarz with equality along $A^{-1}B^T q_h$ for nonzero pressure. The inf-sup hypothesis and $(\mathrm{div}\, v)^2 \leq 2|\varepsilon(v)|^2$ bound this supremum above and below by positive multiples of $q_h^T M q_h$. On the reference square the consistent and row-sum lumped mass matrices are positive definite and equivalent. Rescaling and assembly preserve these bounds. Hence $Z \asymp (1/2 + \lambda^{-1})M_\ell$ and Eq. (S18) gives $FF^T \asymp \mathcal{P}^{-1}$.

Set $R = Z^{-1/2}BA^{-1/2}$. Since $RR^T \preccurlyeq I$, $\| R \|_2 \leq 1$. Indeed, $I - RR^T = \lambda^{-1}Z^{-1/2}MZ^{-1/2} \succcurlyeq 0$, where $\preccurlyeq$ denotes the order of quadratic forms. Normalization of the saddle system [3] and direct block multiplication give

$$N = \mathcal{P}^{-1/2}K\mathcal{P}^{-1/2} = \begin{bmatrix} I & R^T \\ R & RR^T - I \end{bmatrix}, \qquad N^{-1} = \begin{bmatrix} I - R^T R & R^T \\ R & -I \end{bmatrix}. \tag{S19}$$

The contraction bound on $R$ bounds the norm of every block in Eq. (S19) and hence the norms of both matrices. On $X_0 = \mathrm{range}(F^T) = (\mathrm{ker} F)^\perp$, the map $D_0{}' = \mathcal{P}^{1/2}F|_{X_0}$ is bijective. Its squared singular values are the eigenvalues of $\mathcal{P}^{1/2}FF^T\mathcal{P}^{1/2}$, bounded above and below by the preceding equivalence. Thus $\widetilde{K}|_{X_0} = (D_0{}')^T N D_0{}'$ and its inverse have bounded norm.

Write $T = SG|_{X_0}$. The squared norm of the strain contribution before scaling is $x_u^T F_u^T A F_u x_u$, bounded by Section S2. Divergence is bounded by that strain contribution and the pressure value norm by mass equivalence. Therefore $T$ is bounded. Both $H$ and $H^{-1} = S^{-1}JS^{-1}$ are bounded because $S$ is fixed and $\lambda^{-1} \leq 1$. On $Y \oplus X_0$ the factorization is

$$\mathcal{A}_S = \begin{bmatrix} I & 0 \\ T^T H^{-1} & I \end{bmatrix} \begin{bmatrix} H & 0 \\ 0 & -\widetilde{K}|_{X_0} \end{bmatrix} \begin{bmatrix} I & H^{-1}T \\ 0 & I \end{bmatrix}. \tag{S20}$$

In Eq. (S20), the term $T^T H^{-1} T = \widetilde{K}|_{X_0}$ cancels the lower diagonal block. Negating the triangular off-diagonal blocks gives their inverses. All three factors and inverses are uniformly bounded. Since $G$ vanishes on $\mathrm{ker} F$, the complementary subspace $\{0\} \oplus \mathrm{ker} F$ is precisely the kernel. The load belongs to $Y \oplus X_0$ by construction. By symmetry, the reciprocal of the inverse norm on this subspace is the smallest nonzero eigenvalue magnitude of the first-order system.

## S4. Projectors and local amplitudes

### *S4.1. Signal addresses*

The projectors in Eq. (9) separate the displacement and pressure coefficients from the quadrature variables. Each is the sum of the outer products of the basis states corresponding to its admissible addresses. A phase change on the complement of these addresses gives the reflection $2P - I$. The circuit evaluates the address conditions and erases the test bits after the phase change.

At a node the horizontal displacement precedes the vertical displacement, and the horizontal node index varies fastest. For the strain rows the channel varies fastest, followed by the horizontal and vertical Gauss indices and then the horizontal and vertical cell indices. The two coordinates of a node require $L + 2$ bits each, those of a fine cell $L$ bits each and the level $\lceil \log_2(L + 1) \rceil$ bits. Integers are stored with the low bit first and extended with zeros. The high bit appears on the left in the two-bit field labels. All unspecified bits, including those for selection, decoding and arithmetic, are zero.

In $X$ the direction bit and seven success flags vanish. Displacements occupy physical field 0, with components 0 and 1 for horizontal and vertical motion, respectively. The fine grid (family 0, level 0) has node indices from 0 to $2n$ in each direction. The auxiliary grids (family 1, levels $j = 0, \ldots, L - 1$) have indices from 0 to $2^j$. The clamp removes the displacement nodes with horizontal index zero from both families. Pressure occupies physical field 1 and retains all nodes with indices from 0 to $n$.

In $Y$ the direction bit and the seven flags are one and the physical field is zero. Each fine cell index ranges from 0 to $n - 1$. Two bits per coordinate distinguish the three Gauss points in increasing order, starting at zero. For field label 00, channels 0 and 1 correspond to the normal strains and channel 2 to shear. Divergence and pressure occupy channel 0 of fields 10 and 11, respectively.

### *S4.2. Fine elements*

On the unit interval let $t_g = (1 + \xi_g)/2$ and $\omega_g = w_g/2$, with $\xi_g$ and $w_g$ the three Gauss-Legendre nodes and weights on $[-1,1]$. Thus $\xi_g$ takes values $-\sqrt{3/5}, 0, \sqrt{3/5}$ and $w_g$ takes $5/9, 8/9, 5/9$. For tensor Lagrange polynomials with equally spaced nodes, the derivative scale is $1/h$ and the row weight is $h\sqrt{\omega_{g_1}\omega_{g_2}}$.

Consider an entry $V_{ic}$ of $\sqrt{2}ED_*^{-1/2}$, $DD_*^{-1/2}$ or $W(M_\ell/2)^{-1/2}$, where $i$ identifies the quadrature point and channel and $c$ identifies the basis function. A nonzero entry corresponds to a node of the element containing the quadrature point. Thus a row gives the local nodes and components, whereas a column gives the incident cells, Gauss points and channels. The nodal indices relative to the element origin determine the local offsets.

The absolute sums $r_i = \sum_c |V_{ic}|$ and $l_c = \sum_i |V_{ic}|$ are evaluated before imposing the clamp, using the unrestrained energy diagonals. The amplitudes $\sqrt{|V_{ic}|/r_i}$ and $\sqrt{|V_{ic}|/l_c}$ on the common address $(i, c)$ then have unit norm over the row and column, respectively. With $\beta = \max_{V_{ic} \neq 0} \sqrt{r_i l_c}$, the intermediate rotation takes a flag from zero to one with signed amplitude

$$\operatorname{sign}(V_{ic})\sqrt{r_i l_c}/\beta. \tag{S21}$$

The product of the two amplitudes and Eq. (S21) gives $V_{ic}/\beta$. The corresponding rotation about the Pauli $y$ axis has angle twice the arcsine of Eq. (S21). For finite $\lambda$ the additional factor $(1 + 2/\lambda)^{-1/2}$ in the pressure amplitude recovers $WF_p$ without changing the normalization. Reversal of the row preparation completes the map. The two flags for displacement select a free column and a successful rotation, thereby imposing the clamp. Pressure requires three flags for the two incident sides and the rotation. The remaining flags complete the seven-bit word on the row side.

The absolute sums depend only on the local Gauss and component indices, endpoint or midpoint position and whether a cell touches the first or last boundary in each direction. A $4 \times 4$ mesh contains every such incidence, since an interior cell then has two interior endpoints and an interior vertex has its full support. Small meshes use the same bounds. The maxima are $\beta_\varepsilon \approx 3.507$, $\beta_d \approx 2.292$ and $\beta_p \approx 1.958$. The rotations use the unrounded maxima.

### *S4.3. Auxiliary elements*

Each edge on level $j$ spans $m_j = 2^{L-j}$ fine elements. Write a fine element index as $m_j b + v$. Within this construction $b$ is the parent index and $0 \le v < m_j$ is the remainder. The row chooses each parent corner with amplitude $1/2$ and adds its two endpoint bits to the parent coordinates to form the node. A normal strain fixes the associated component. Shear and divergence choose either component with amplitude $1/\sqrt{2}$. A column at a node with $s$ incident parent cells selects each with amplitude $1/\sqrt{s}$, each of its $m_j^2$ children with amplitude $1/m_j$, and a Gauss pair with amplitude $\sqrt{\omega_{g_1}\omega_{g_2}}$. For strain the column chooses its normal or shear channel with equal amplitude $1/\sqrt{2}$. These choices determine the same incidence word from either side. Invalid boundary neighbors carry zero amplitude.

For a bilinear vector basis function, each incident square contributes $2/3 + 1/3 = 1$ to its energy, since the integral of the square of a linear endpoint function is $1/3$. Thus the diagonal is $s$. The derivative direction is the component axis for normals and divergence, the other axis for shear. Its sign is negative at the lower endpoint and positive at the upper. With $v, g$ taken in the transverse direction, the remaining factor is $u = (v + t_g)/m_j$ at the upper transverse endpoint and $1 - u$ at the lower. The factor $h/h_j = 1/m_j$ follows from quadrature and differentiation. Consequently the target absolute entry is the transverse factor times $\sqrt{\omega_{g_1}\omega_{g_2}}/(m_j\sqrt{s})$, with an additional $\sqrt{2}$ for normal strain. Dividing this entry by the two incidence amplitudes and the transverse factor gives 4 for either strain channel and $\sqrt{8}$ for divergence.

The binary expansion of $v$ gives a convenient representation of the transverse coordinate. Address zero has probability $1/m_j$ and contributes amplitude $t_g$ to the target state with value one. Address $k + 1$ has probability $2^k/m_j$ and contributes bit $k$ of $v$, for $0 \le k < L - j$. These probabilities sum to unity. Reversing the address preparation and projecting onto address zero gives the weighted sum $u$. Complementing both the bit and $t_g$ gives $1 - u$ at the other endpoint. A phase accounts for the sign of the derivative. The target, two flags for the incident sides and four padding flags form the row success word.

In the compiled examples only the three Gauss coordinates $t_g$ are rounded to the nearest multiple of $2^{-12}$ before the rotation angles are evaluated. The angles use floating-point arithmetic. The Gauss weights, the binary representation of the cell index and the register widths are unchanged.

### *S4.4. Assembly*

A displacement basis function belongs to a particular family and level, whereas an integration point receives contributions from every level. Thus only the row preparation assigns a family and level amplitude, equal to the corresponding fine or auxiliary normalization divided by $\alpha_i$. The column address already fixes both labels. Each entry carries one such amplitude, and normalization of the row state gives the sums of squares in Eq. (10).

For a forward unitary $V$ from the column to the row flag convention, the two directions together give $\begin{bmatrix} 0 & V \\ V^\dagger & 0 \end{bmatrix}$ in row, column order. The adjoint $V^\dagger$ reverses the preparations and the central rotation.

With $w_i = s_i\alpha_i/\alpha_G$, the column preparations assign amplitudes $(w_\varepsilon, w_p, w_d, 0)$ for displacement and $\left(0, \sqrt{w_\varepsilon^2 + w_d^2}, 0, w_p\right)$ for pressure, in label order 00, 01, 10, 11. The circuit reverses these preparations on returning to the column side. Each of the three field branches reverses direction. The pressure branch toggles the physical field. The rejected label 01 preserves direction and flips one success flag, precluding projection back into $X$. The circuit decodes the three field labels and the outer selector reversibly, then erases the decoder bits. Projecting leaves $s_iG_i/\alpha_G$ in block row $i$, its transpose in reverse and zero diagonal blocks.

The local term $H$ separates into the strain block $s_\varepsilon^2 I$ and the coupled dilatation and pressure block $H_s = \begin{bmatrix} s_d^2/\lambda & -s_ds_p \\ -s_ds_p & 0 \end{bmatrix}$. Hence $\alpha_J = \max(s_\varepsilon^2, \| H_s \|_2)$. With $V_s = H_s/\alpha_J$ and $B_s = (I - V_s^2)^{1/2}$, the matrix $\begin{bmatrix} V_s & B_s \\ B_s & -V_s \end{bmatrix}$ acts on the pair and one flag. It is symmetric and squares to the identity because $V_s$ and $B_s$ commute. For strain, the amplitude of retaining the flag at zero is $s_\varepsilon^2/\alpha_J$. Complementing the row flag on either side of the local operation matches its zero signal convention. A change in one success flag suppresses the local contribution on column inputs. Combining the local term with Eq. (11) gives Eq. (9). The field scales for both the spectral and circuit calculations are

$$(s_\varepsilon, s_d, s_p) \approx (0.6888, 0.8939, 0.5308). \tag{S22}$$

The field scales determined on the coarsest mesh (Section S7.3) remain fixed. Their unrounded values in Eq. (S22) apply to all meshes and material parameters.

### *S4.5. Direct encoding of the mixed system*

The displacement and pressure coordinates in $X$ separate the contributions to $\widetilde{K}$. With $G_\varepsilon, G_d, G_p$ restricted to their respective input fields, the displacement block is $G_\varepsilon^T G_\varepsilon$, the coupling is $-G_d^T G_p$ and the pressure block is $-\lambda^{-1} G_p^T G_p$. The opposite coupling is its transpose, and the pressure block vanishes at $\lambda = \infty$. Using separate work registers for the two factors preserves the success condition of the first map while the second acts. Projection then gives the product of the projected maps, with a phase supplying the negative sign where required.

The relative weights of the blocks follow from the nonnegative $2 \times 2$ matrix $B_c = (b_{ij})$ in Eq. (12), with $i, j$ denoting displacement or pressure. Replacing a vector by its componentwise absolute value preserves or increases the absolute Rayleigh quotient of a symmetric nonnegative matrix. Since the off-diagonal entries are positive, neither entry of a nonnegative maximizing vector can vanish. Thus the eigenvalue $\alpha_{\text{blk}} = \| B_c \|_2$ has an eigenvector $v$ with positive entries.

For row $i$ the amplitude of column $j$ is $\sqrt{b_{ij}v_j/(\alpha_{\text{blk}}v_i)}$. The sum of its squares over $j$ is unity by the eigenvector equation. Interchanging the indices gives the corresponding column preparation. The two amplitudes multiply to $b_{ij}/\alpha_{\text{blk}}$, canceling the normalization $b_{ij}$ of each nonzero signed block. Both field spaces are padded to a common size, with unused addresses excluded. Reversing the row preparation and projecting gives the desired block divided by $\alpha_{\mathrm{blk}}$. The two coupling blocks are adjoints.

For the full product in Eq. (12), the local operation has normalization $\| J \|_2 = \left(\lambda^{-1} + \sqrt{\lambda^{-2} + 4}\right)/2$ by diagonalizing the dilatation-pressure pair. A scalar contraction on each local eigenspace can be implemented with a single flag as in Section S4.4. The two outer maps have equal normalization $(\sum_i \alpha_i^2)^{1/2}$, as follows from Eq. (11) with unit field scales.

## S5. Load preparation

The unit traction acts only on the vertical displacement along the right edge. Its integral against the three quadratic basis functions on each fine edge gives $(1,4,1)/(6n)$. The corresponding energy diagonal involves the square of the horizontal derivative and twice the square of the vertical derivative. On the unit interval the squared endpoint and midpoint basis functions integrate to $2/15$ and $8/15$, respectively, and their squared derivatives to $7/3$ and $16/3$. Assembly gives diagonal entries $14/15$ at the corners, $28/15$ at the other vertices and $8/3$ at the midpoints. Scaling the nodal forces by the inverse square roots of these entries gives

$$\frac{\sqrt{15/14}}{6n}, \qquad \frac{\sqrt{15/28}}{3n}, \qquad \frac{1}{\sqrt{6}\,n} \tag{S23}$$

for the corners, remaining vertices, and midpoints, respectively. Summing the squares in Eq. (S23) with multiplicities $2, n-1, n$ gives $19/(84n)$. On level $j$, injection preserves each bilinear edge function, so the load entries are its trapezoidal weights divided by $\sqrt{s}$. For $N_j = 2^j$ they are $1/(2N_j)$ at the endpoints and $1/(\sqrt{2}N_j)$ elsewhere. Their squared sum is $1/(2N_j)$. Summing the geometric series yields

$$\| a \|_2^2 = 19/(84n) + 1 - 1/n. \tag{S24}$$

The pressure and quadrature components of $a$ vanish. The contribution of each family and level to Eq. (S24), divided by $\| a \|_2^2$, gives its probability in the normalized load. On the fine grid the midpoints account for $14/19$ of the fine contribution. Both midpoints and vertices use a uniform index from 0 to $n-1$. For the vertices, splitting the amplitude at index zero equally between the two corners accounts for their smaller weights in Eq. (S23). The same construction with $N_j$ indices gives the auxiliary vertex weights. The right-edge coordinate and vertical component identify the loaded degrees of freedom. The remaining registers retain their column signal values, and a phase of $\pi$ gives $r = -a/\| a \|_2$.

## S6. Inverse polynomial and readout precision

### *S6.1. Inverse approximation and measurement*

The spectral bound in Section S3 permits a positive cutoff $\tau$ below the smallest nonzero eigenvalue magnitude of the exact first-order matrix. For the systems in Section S7, the computed spectra place both $\tau = 0.05$ and $0.025$ within this gap. Normalization changes the cutoff to $\delta = \tau/\alpha < 1$ in Eq. (13). Let $T_m$ be the Chebyshev polynomial of the first kind, $T_m(\cos\theta) = \cos(m\theta)$. For a prescribed residual $\rho_* = 10^{-5}$ the parameters of the polynomial are given by

$$m = \left\lceil \frac{\operatorname{arcosh}(1/\rho_*)}{2\operatorname{artanh}(\delta)} \right\rceil, \qquad a_0 = \frac{1+\delta^2}{1-\delta^2}, \qquad \rho = \frac{1}{T_m(a_0)}. \tag{S25}$$

$$R_m(v) = \frac{T_m\left(a_0 - 2v/(1-\delta^2)\right)}{T_m(a_0)}, \qquad q_m(t) = \gamma\,\frac{1 - R_m(t^2)}{t}, \qquad \gamma = \min\{\sqrt{\delta/m}, \delta/(1+\rho)\}. \tag{S26}$$

The numerator in Eq. (S26) vanishes at zero, so the quotient extends to an odd polynomial of degree $d = 2m - 1$ with $q_m(0) = 0$. For $\delta \le |t| \le 1$ the Chebyshev argument belongs to $[-1,1]$. Since $T_m(\cosh u) = \cosh(mu)$ and $a_0 = \cosh(2\,\mathrm{artanh}\,\delta)$, Eq. (S25) bounds the relative inverse residual by $\rho \le \rho_*$. In the gap the argument lies in $[1, a_0]$. On this interval $T_m{}'$ is positive and nondecreasing, since $\sinh(mu)/\sinh u$ is a sum of paired exponentials with nonnegative derivative for $u \ge 0$. Thus

$$0 \le 1 - R_m(t^2) \le \min(1, mt^2/\delta). \tag{S27}$$

The largest slope of $1 - R_m(v)$ with respect to $v = t^2$ in Eq. (S27) is $2T_m{}'(a_0)/[(1-\delta^2)T_m(a_0)] \le m/\delta$ since the derivative ratio reduces to $m\tanh(2m\,\mathrm{artanh}\,\delta)/\delta$. Inside the gap, dividing the right side of Eq. (S27) by $|t|$ gives at most $\sqrt{m/\delta}$. Outside the gap, $|R_m(t^2)| \le \rho$ gives $|1 - R_m(t^2)|/|t| \le (1+\rho)/\delta$. This proves $|q_m| \le 1$ on the full interval. For the ideal matrix the spectral expansion therefore bounds the absolute compliance bias by $\rho \parallel a \parallel_2^2/\tau$. Some zero modes may shift into the gap on rounding. Their contribution to the work depends on the shifted eigenvalues and the projection of the load onto their eigenvectors.

The contribution of a mode to the work depends on the component of the load in that mode. For orthonormal eigenvectors $v_i$ with eigenvalues $\xi_i$, the polynomial estimate of the work is $-\sum_i (v_i^T a)^2\, q_m(\xi_i/\alpha)/(\alpha\gamma)$, where the value at zero follows by continuity.

The real odd polynomial construction of Gilyén et al. [4] requires $d$ alternating applications of the encoding and its inverse. In quantum singular value transformation (QSVT) the phase rotations act through $2P - I$. For odd degree, reversing the phase signs conjugates the scalar singular-value polynomial. An equal superposition of the two phase choices and its overlap with the same state give the real part of the polynomial in the signal block. The controlled phase rotations allow both choices to share the same $d$ operator applications. The Hadamard test combines the transformed and unchanged load states, retaining the selector without postselection. The squared norm of half their difference gives $p_- = (1 - H_m)/2$, and hence $\mathcal{C}_m = \parallel a \parallel_2^2 (2p_- - 1)/(\alpha\gamma)$.

With $M_a$ phase samples in standard amplitude estimation [5], the probability error is bounded by $2\pi\sqrt{p_-(1-p_-)}/M_a + \pi^2/M_a^2$ with probability at least $8/\pi^2$. Let $\mathcal{C}_b$ be a positive lower bound on $\mathcal{C}$. By Section 2.4 of the main text, $\mathcal{C}_b = 1$ is admissible for the clamped square. The product $\epsilon\mathcal{C}_b$ gives a sufficient absolute tolerance on the work. For comparison, setting $\mathcal{C}_b = \mathcal{C}$ uses the compliance from the direct solution. Half of the tolerance is assigned to the deterministic error and half to amplitude estimation. The required number of phase samples is the smallest power of two $M_a \ge 2$ satisfying

$$\frac{2 \parallel a \parallel_2^2}{\alpha\gamma}\left(\frac{\pi}{M_a} + \frac{\pi^2}{M_a^2}\right) \le \frac{\epsilon\mathcal{C}_b}{2}. \tag{S28}$$

Equation (S28) follows from Eq. (14) and $p_-(1-p_-) \le 1/4$. For 11 independent runs, the probability that the median falls outside the tolerance is bounded by $\sum_{k=6}^{11}\binom{11}{k}p_f^k(1-p_f)^{11-k}$ with $p_f = 1 - 8/\pi^2$. Each run uses one initial test preparation and $M_a - 1$ Grover iterations, each with a preparation and its inverse. Counting a controlled use of the operator or its inverse as one query gives $11(2M_a - 1)d$ queries. The estimate assumes exact phases and reflections. It excludes the gates for load preparation, additional controls, phase synthesis, reflections, routing, and error correction.

For a fixed cutoff below the uniform gap, Eq. (S25) gives $m$ proportional to $\alpha$ as the mesh is refined, since $\operatorname{artanh}(\tau/\alpha)$ is asymptotic to $\tau/\alpha$. Here the residual target is fixed and satisfies the deterministic tolerance for the exact operator. Both terms in the minimum in Eq. (S26) are proportional to $1/\alpha$, so $\alpha\gamma$ stays bounded away from zero. As the squared load norm in Eq. (S24) tends to unity, Eq. (S28) admits a bounded sample count for fixed tolerance and $\mathcal{C}_b = 1$. The growth in the number of controlled applications therefore comes from the polynomial degree and is proportional to $\sqrt{L}$ for the first-order encoding.

### *S6.2. Effect of transverse coordinate rounding*

Let $e$ denote the maximum absolute error in the three transverse Gauss coordinates on the unit interval. A common rounded value is used at every level, and the opposite endpoint uses its complement. For a vector of auxiliary coefficients $c$, let $w$ denote the associated bilinear displacement. The nested spaces place $w$ on the grid of spacing $2h$. Within a fine element, changing the transverse coordinate by $\Delta t_y$ changes the horizontal derivative by exactly $h\Delta t_y\, \partial_{xy} w$, since this derivative is linear in the vertical coordinate. The same argument applies to the vertical derivative.

On a square of side $2h$, $\partial_x w$ is linear in the transverse direction. Rescaling the derivative estimate for this linear polynomial and summing over the squares gives $h \parallel \partial_{xy} w \parallel_0 \lesssim |w|_1$, with the mixed derivative taken element by element. The tensor quadrature integrates the squared mixed derivative exactly. The perturbation in each weighted derivative vector is thus bounded by a constant times $e|w|_1$. The synthesis estimate preceding Eq. (S16) bounds $|w|_1$ by a constant times $\parallel c \parallel_2$. Only the two off-diagonal blocks in Eq. (6) change, by a scaled map and its transpose. Squaring this symmetric perturbation gives the two Gram matrices of the change in the scaled map. The perturbation norm therefore equals the norm of the change in the scaled map. With $\hat{\mathcal{A}}_S$ denoting the rounded matrix, the resulting estimate is

$$\parallel \hat{\mathcal{A}}_S - \mathcal{A}_S \parallel_2 \leq C_0 e. \tag{S29}$$

The constant $C_0$ in Eq. (S29) is independent of the number of levels and of $\lambda$ for fixed field scales. The min-max characterization of the ordered eigenvalues bounds their individual shifts by the same quantity, since every unit Rayleigh quotient changes by at most $C_0 e$. A sufficient condition for the cutoff to separate the two groups is $C_0 e < \min(\tau, \sigma_{\min}^{+} - \tau)$. For the meshes in Section S7 the perturbation norm is available directly.

For a common set of rounded coordinates, the perturbation depends only on the two mixed derivatives, each constant on every square of side $2h$. Hence the map from auxiliary coefficients to changes of the quadrature values has rank at most $2(n/2)^2$. On the original kernel the quadrature variables vanish, so only this map acts. If the original kernel has dimension $k_0$, at least $k_0 - 2(n/2)^2$ of its directions remain in the kernel. For example, the fine and coarse representations of $(0, x_1)^T$ cancel exactly when their coefficients have opposite signs and the same physical amplitude. Both derivatives of this field are unchanged by transverse rounding.

### *S6.3. Compliance relative to a refined mesh*

Let $\mathcal{C}_h$ denote the direct mixed compliance on a mesh of spacing $h$, and let $\mathcal{C}_{\mathrm{ref}} > 0$ denote the direct mixed compliance on a finer mesh under the same traction. The approximation $\mathcal{C}_{m,h}$ includes every mode of the rounded operator in Eq. (13). Let $\hat{\mathcal{C}}_h$ be the median of 11 independent estimates of this work obtained from Eq. (14). On the event that at least six estimates lie within the measurement allowance, the median lies in the same interval. Adding and subtracting the two intermediate values of the work and applying the triangle inequality gives

$$\frac{\left|\hat{\mathcal{C}}_h - \mathcal{C}_{\mathrm{ref}}\right|}{\mathcal{C}_{\mathrm{ref}}} \leq \frac{\left|\mathcal{C}_h - \mathcal{C}_{\mathrm{ref}}\right| + \left|\mathcal{C}_{m,h} - \mathcal{C}_h\right| + B_M}{\mathcal{C}_{\mathrm{ref}}}. \tag{S30}$$

Here $B_M$ is the left side of Eq. (S28) evaluated at the selected $M_a$. It bounds the change in work due to measurement. Under the ideal operations of Section S6.1, Eq. (S30) holds with probability at least 0.99. The first term measures the change in compliance with mesh refinement and the second the effect of rounding and polynomial inversion. Both differences use unrounded values. The reference is the mixed solution on the finer mesh, whose own discretization error would enter an estimate relative to the continuum solution.

## **S7. Spectrum and compliance of the clamped square**

### *S7.1. Volume constraint and mesh refinement*

The displacement formulation penalizes the dilatation at every integration point through the term $\lambda D^T D$ in the stiffness $A + \lambda D^T D$. The mixed formulation constrains its projection onto the pressure space. At incompressibility, i.e., $\lambda^{-1} = 0$ in Eq. (2), the $16 \times 16$ mesh gives $\| Du_h \|_2 = 0.050$ and $\| W^T Du_h \|_2 < 10^{-14}$. Thus the weak constraint in Eq. (7) permits local volume changes.

As $\lambda$ increases, the displacement formulation becomes progressively stiffer, whereas the mixed compliance and the first-order spectral gap approach finite limits (Table S2). For successive doublings of $n$ from 2 to 128, the errors in Fig. 4 and Table S2 are absolute differences in compliance relative to the mixed solution at $n = 128$ for each $\lambda$.

**Table S2.** Clamped square under unit traction. The excess is the percentage by which the mixed compliance at $n = 128$ exceeds its incompressible limit ($\mathcal{C}_{128}(\infty) \approx 2.021$). The errors, first-order gap $\sigma_{\min}^{+}$ and normalized inverse gap $\alpha/\sigma_{\min}^{+}$ are for $n = 16$.

| $\lambda$ | Excess (%) | $Q_2$ error (%) | Mixed error (%) | Gap | Inverse gap |
| --- | --- | --- | --- | --- | --- |
| 1 | 32 | 0.054 | 0.041 | 0.072 | 130 |
| $10^2$ | 0.69 | 1.3 | 0.20 | 0.059 | 150 |
| $10^4$ | 0.0070 | 1.8 | 0.21 | 0.058 | 150 |
| $10^6$ | 0.000070 | 1.9 | 0.21 | 0.058 | 150 |
| $\infty$ | 0 | N/A | 0.21 | 0.058 | 150 |

The fine grid representation in Figs. 4c and 4d consists of the first block of $F_u$ with the auxiliary terms omitted from Eq. (10). The pressure block, fine element normalizations and field scales are common to both representations. On the four coarsest meshes, the smallest eigenvalue of $BA^{-1}B^T$ relative to $M$ decreases from 0.34 to 0.31. This measure of stability is independent of $\lambda$ at fixed $\mu$.

With all grids retained, the normalized inverse gap for the separate blocks is 3.3 to 6.7 times that of the first-order system over the 20 cases considered. Both formulations use the exact element maps. At incompressibility the difference persists even with unit field scales. For $S = I$ the first-order inverse gaps of 100, 130, 160 and 180 in order of refinement all fall below the corresponding values for the separate blocks (Table 1).

The number of eigenvalues in $(-r, r)$ equals the difference obtained by subtracting the negative inertia of $\mathcal{A}_S + rI$ from that of $\mathcal{A}_S - rI$. The local contributions cancel, leaving only the difference between the negative inertias of the two Schur complements. Increasing $r$ from $(1 - 10^{-6})\sigma_{\min}^{+}$ to $(1 + 10^{-6})\sigma_{\min}^{+}$ increases the count from the nullity to one more than the nullity for all 40 first-order matrices. Thus the two radii bracket the smallest nonzero eigenvalue magnitude. The same calculation for $\widetilde{K}$ confirms the gaps in Table 1.

At $\lambda = 10^6$ the minimum-norm solutions give $p_X > 0.53$ and $\eta > 0.57$ on all four meshes. Thus, more than half of the squared solution norm lies in the frame coordinates. Table S9 gives the numerical settings.

### *S7.2. Effect of coordinate rounding on compliance*

The cutoff inverse omits modes with eigenvalue magnitudes below $\tau$. The polynomial acts on the entire spectrum of the same rounded matrix. On both meshes the change in work due to coordinate rounding exceeds the additional change on replacing the cutoff inverse by the polynomial (Table S3).

Before decomposition into elementary gates, the projection onto the signal space retains only those paths along which a signal basis vector can return to this space. After rescaling by $\alpha$, the largest entrywise differences between the projected circuits and the independently assembled matrices with rounded coordinates are $5.0 \times 10^{-16}$ and $3.9 \times 10^{-16}$ for $n = 2$ and 4, respectively. Reducing the amplitude threshold tenfold leaves both projections unchanged (Table S9).

**Table S3.** Compliance at $\lambda = 10^6$ with 12 fractional bits and $\tau = 0.05$. Changes in work are given in parts per million of the direct solution. The first change is due to coordinate rounding with the cutoff inverse and the second to replacing this inverse by the polynomial. The total uses unrounded values.

| $n$ | Direct work | Rounding | Polynomial | Total |
| --- | --- | --- | --- | --- |
| 2 | 1.954 | 43.25 | 4.836 | 48.08 |
| 4 | 1.996 | 15.04 | 0.4217 | 15.46 |

The $k_0$ eigenvalues of smallest magnitude form a cluster near zero. At 12 fractional bits the number of shifts exceeding $10^{-12}$ reaches the bound $2(n/2)^2$ of Section S6 (Table S4). Raising the threshold to $10^{-11}$ changes only the count for $n = 8$, from 32 to 30.

**Table S4.** Spectrum at $\lambda = 10^6$ and 12 fractional bits. The perturbation in Eq. (S29) is relative to $\| \mathcal{A}_S \|_2$. Projection gives the norm of the unit load projected onto the cluster. The gap is the smallest eigenvalue magnitude outside the cluster.

| $n$ | Relative perturbation | Cluster maximum | Projection | Resolved of $k_0$ | Gap |
|---|---|---|---|---|---|
| 2 | $4.311 \times 10^{-5}$ | $6.811 \times 10^{-10}$ | $2.243 \times 10^{-5}$ | 2 of 4 | 0.06449 |
| 4 | $4.894 \times 10^{-5}$ | $1.253 \times 10^{-9}$ | $4.633 \times 10^{-6}$ | 8 of 16 | 0.06074 |
| 8 | $4.738 \times 10^{-5}$ | $1.535 \times 10^{-9}$ | $2.868 \times 10^{-6}$ | 32 of 56 | 0.05875 |

Throughout the range of precision in Fig. S1, the two cutoffs separate the cluster from the rest of the spectrum. The largest perturbation norm, $6.3 \times 10^{-4}$, is smaller than the distance from either cutoff to the exact spectrum. The eigenvalues in the cluster remain below $6.2 \times 10^{-8}$ in magnitude. At 16 bits no shift exceeds $10^{-12}$.

The change in sign of the error in the work on the $8 \times 8$ mesh accounts for the minimum in Fig. S1b. The polynomial estimate lies above the mixed compliance at 12 bits and below it at 14 bits. Partial cancellation of the rounding and polynomial errors therefore gives closer agreement at 14 bits than at full precision. The Chebyshev recurrence on the assembled matrices permits this comparison at different precisions without recompiling the circuits.

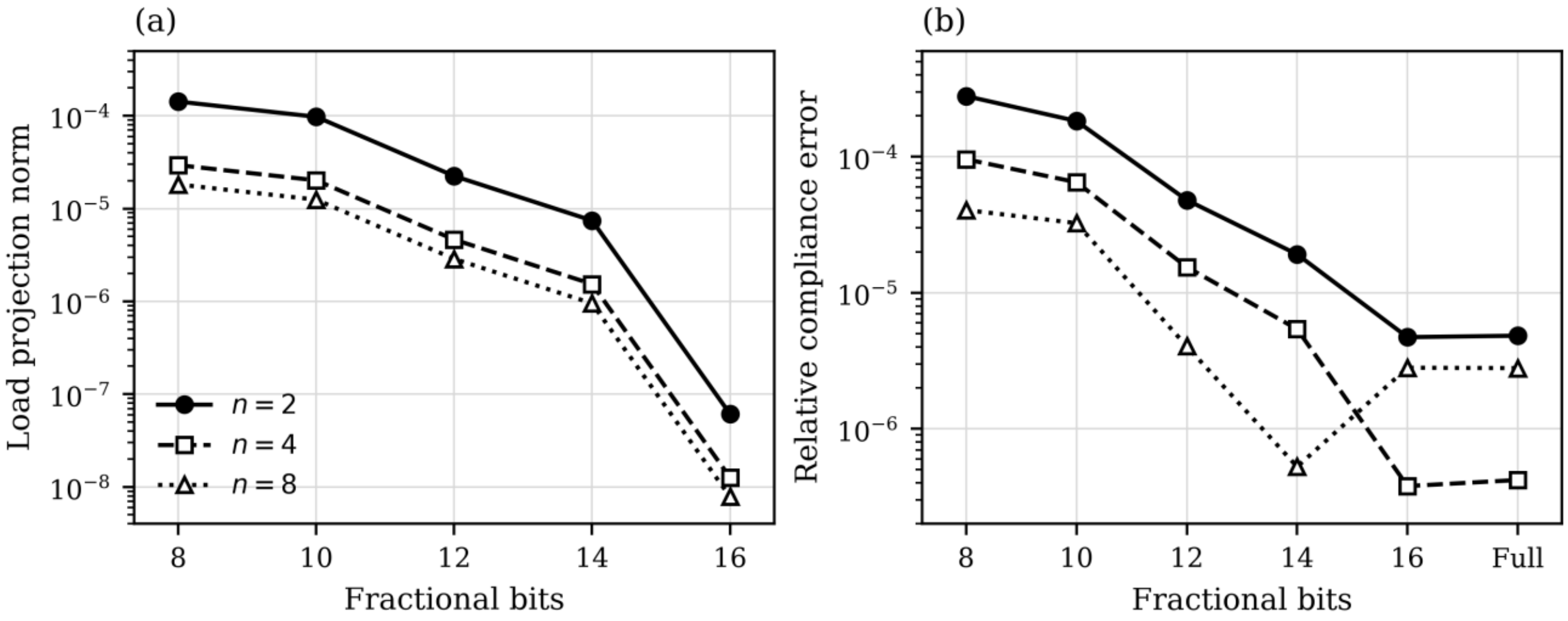

**Fig. S1.** Effect of the transverse coordinate precision at $\lambda = 10^6$ and $\tau = 0.05$. (a) Projection of the normalized load onto the cluster near zero. (b) Absolute relative error in the polynomial estimate of the discrete work. Full denotes floating-point coordinates without additional rounding.

### *S7.3. Field scaling and circuit size*

The field scales affect both the inverse gap and the overlap of the load with the solution. The values in Eq. (S8) were selected by minimizing $(\alpha_{\text{trial}}/\sigma_{\min}^{+}) \| a \|_2 \| z \|_2$ on the $2 \times 2$ mesh at $\lambda = 10^6$, where $z$ is the minimum-norm solution. The preliminary estimate $\alpha_{\text{trial}}$ used auxiliary strain and divergence factors of 3.565 and 3.245. The reported normalizations use $4$ and $\sqrt{8}$ from Section S4.3.

Only the address registers grow with the mesh. Together the node, cell, level and bit indices require $2(L + 2) + 2L + 2\lceil \log_2(L + 1) \rceil$ qubits. Adding the 56 fixed qubits in Table S9 gives the widths in Table 2.

In Fig. 5a, decoding the selector and two field bits once replaces three controls at each field operation by a single shared control. In both circuits the pressure flag controls the change of physical field and the four padding flips on either side of the pressure operation. On inactive branches, paired calculations of local indices, coordinates and arithmetic cancel, and the rotation angles vanish. Reversing the decoding restores the control bits before the local material operation.

Strain accounts for most of the CX gates (Table S5). Before rounding, the separate contributions sum to the counts in Table 2.

**Table S5.** CX gates in thousands for one application with shared controls. The last column includes selection, rejection, padding, field changes and the local term. Each contribution is rounded independently.

| $n$ | Strain | Divergence | Pressure | Remaining gates |
| --- | --- | --- | --- | --- |
| 2 | 2,000 | 550 | 10 | 1.1 |
| 4 | 2,000 | 570 | 13 | 1.1 |

### *S7.4. Accuracy of the measured work*

The shear field in Section 2.4 gives $\mathcal{C}_b = 1$ on every mesh. Using the known compliance in its place in Eq. (S28) nearly doubles the allowable absolute error and halves the sample count (Table S6).

Halving the cutoff nearly doubles the polynomial degree and doubles the sample count. Thus, the number of controlled applications increases approximately fourfold, while the absolute error in the work remains below $10^{-4}$ for both polynomials on all three meshes.

**Table S6.** Estimated controlled applications in billions for a 1% relative tolerance in the discrete work. The phase sample count $M_a$ is for $\mathcal{C}_b = 1$. The last column uses the known compliance.

| $n$ | $\tau$ | Degree | $M_a$ | $\mathcal{C}_b = 1$ | $\mathcal{C}_b = \mathcal{C}$ |
| --- | --- | --- | --- | --- | --- |
| 2 | 0.05 | 1,339 | 65,536 | 1.9 | 0.97 |
| 4 | 0.05 | 1,641 | 65,536 | 2.4 | 1.2 |
| 8 | 0.05 | 1,895 | 65,536 | 2.7 | 1.4 |
| 2 | 0.025 | 2,677 | 131,072 | 7.7 | 3.9 |
| 4 | 0.025 | 3,283 | 131,072 | 9.5 | 4.7 |
| 8 | 0.025 | 3,789 | 131,072 | 11 | 5.5 |

Hölscher et al. [6] simulated inversion and measurement separately. The phases of the odd polynomial in Eq. (S26) follow from Fourier completion and factorization of the resulting Laurent polynomials [7,8]. The rotations act in the two-dimensional subspace associated with each eigenvalue. The squared load projections weight the modal contributions to the work. For $n = 2$ and 4 the spectra follow from the projected circuits. For $n = 8$ the matrix is assembled with the same 12-bit coordinates. The work from the rotations agrees with the Chebyshev recurrence to within $10^{-12}$ for both cutoffs.

The inverse discrete Fourier transform of the two amplitudes of the repeated Grover rotation gives the outcome probabilities. Table S7 uses the bound in Eq. (S28) for the median of 11 independent estimates.

**Table S7.** Contributions to Eq. (S30) as percentages of the mixed compliance at $n = 128$, with $\lambda = 10^6$, $\tau = 0.05$ and $\mathcal{C}_b = 1$. The measurement column gives $B_M$ relative to this reference for a 1% tolerance in the discrete work. The sum of unrounded contributions is rounded up to two significant figures.

| $n$ | Mesh | Rounding and inversion | Measurement | Combined bound |
| --- | --- | --- | --- | --- |
| 2 | 3.3 | 0.0046 | 0.14 | 3.5 |
| 4 | 1.2 | 0.0015 | 0.19 | 1.5 |
| 8 | 0.50 | 0.00040 | 0.21 | 0.72 |

For $n = 2$ and 4, the mesh difference exceeds 1% even after subtracting the inversion and measurement allowances. On the $8 \times 8$ mesh, the combined bound falls below 1%. Halving the cutoff or using the $64 \times 64$ reference leaves this conclusion unchanged.

### *S7.5. Influence of the displacement preconditioner*

Both MINRES calculations use $[(1/2 + 10^{-6})M_\ell]^{-1}$ for pressure. Replacing $F_u F_u^T$ by one algebraic multigrid (AMG) V-cycle on $A$ reduces the iteration count on every mesh (Table S8). The spectral bounds in Sections S2 and S3 still permit changes in the distribution of eigenvalues and in the projections of the load onto their eigenvectors. Both affect MINRES convergence.

**Table S8.** MINRES iterations at $\lambda = 10^6$. The relative residual is the Euclidean norm of the residual evaluated after termination, divided by the load norm.

| Elements per edge | Frame steps | AMG steps | Frame residual | AMG residual |
| --- | --- | --- | --- | --- |
| 8 | 205 | 97 | $4.3 \times 10^{-10}$ | $1.1 \times 10^{-10}$ |
| 16 | 336 | 108 | $1.8 \times 10^{-9}$ | $3.0 \times 10^{-10}$ |
| 32 | 403 | 112 | $6.0 \times 10^{-9}$ | $5.4 \times 10^{-10}$ |

**Table S9.** Numerical settings and checks for the clamped square.

| Calculation | Settings and checks |
| --- | --- |
| Assembly | Quadrature maps and scikit-fem 12.0.2, $n = 2,4,8,16$. Work differences below $2 \times 10^{-12}$ (mixed) and $2.0 \times 10^{-7}$ (displacement). |
| Eigenvalues | Nullities $k_0 = 4,16,56,200$. For shifts $\pm 0.001$, smaller gap from $k_0 + 8$ modes per shift. Fine grid alone, eight modes at zero shift. Residuals below $10^{-10}$. |
| Minimum norm | Least squares from zero, relative residual below $10^{-9}$. |
| Coordinates | 8, 10, 12, 14 and 16 fractional bits and full precision, $\tau = 0.05,0.025$. |
| Circuit projection | All 233 and 905 columns. Gate entries up to $10^{-14}$ in magnitude omitted. Amplitude thresholds $10^{-13}$ and $10^{-14}$ after each operation. |
| Field scales | Differential evolution on natural log scales in $[-2,2]^3$, seed 19, population multiplier 8, up to 35 generations. Unconstrained Nelder–Mead refinement. Repeated estimates within $3 \times 10^{-7}$ of the unrounded scales. |
| Fixed qubits | Selection and field controls (8), success (7), quadrature and field indices (8), incidence (7), local indices and arithmetic (26). |
| Compilation | Python 3.11.10, Qiskit 2.6.1, single-qubit rotations and CX gates, unrestricted connectivity, optimization level zero, seed 19. |
| MINRES | SciPy 1.17.1, zero initial iterate, relative stopping parameter $10^{-13}$, at most 10,000 iterations. |
| AMG | PyAMG 5.4.1, smoothed aggregation with symmetric matrix and strength settings, degree-one energy smoothing by conjugate gradients, coarse grid size at most 50. Translations and rotation $(-x_2, x_1)^T$ on free nodes. NumPy seed 19 before the mesh sequence, other settings at defaults. |